\documentclass[12pt]{article}

\usepackage{amsmath,amssymb,amsthm}
\usepackage[textwidth=16cm,textheight=22.6cm]{geometry}
\usepackage[authoryear,round]{natbib}
\usepackage{float,algpseudocode}
\floatstyle{ruled}
\newfloat{algorithm}{htbp}{loa}
\floatname{algorithm}{Algorithm}
\algrenewcommand\algorithmicrequire{\textbf{Input}}
\algrenewcommand\algorithmicensure{\textbf{Output}}
\makeatletter
\newcommand{\AlgStep}[1]{\State\parbox[t]{\dimexpr\linewidth-\ALG@tlm\relax}{\raggedright #1\strut}}
\makeatother
\usepackage[colorlinks,linkcolor=blue,citecolor=blue,urlcolor=blue]{hyperref}
\usepackage{tikz}
\usepackage{enumitem}
\hypersetup{
  pdftitle={Approximation schemes for bi-criteria scheduling on identical parallel machines with additive assignment costs},
  pdfauthor={Wei Li},
  pdfkeywords={Scheduling, Identical parallel machines, Machine assignment costs, Lexicographic optimization, Approximation schemes}
}

\newtheorem{theorem}{Theorem}
\newtheorem{lemma}[theorem]{Lemma}
\newtheorem{proposition}[theorem]{Proposition}
\theoremstyle{definition}

\newcommand{\doi}[1]{\href{https://doi.org/#1}{\nolinkurl{https://doi.org/#1}}}

\title{ Approximation schemes for bi-criteria scheduling on
identical parallel machines with additive assignment costs}
\author{Wei Li\\
\normalsize School of Mathematics and Statistics, Yunnan University\\
\normalsize \texttt{wlmath@126.com}}
\date{}

\begin{document}
\maketitle

\begin{abstract}
\linespread{1.2}\selectfont
We consider nonpreemptive scheduling on identical parallel
machines with additive assignment costs. Assigning a job to a machine incurs a per-job charge on that
machine and a job-dependent cost. Jobs with the same processing time may have different job-dependent costs. The cost of a machine is the sum of the assignment costs of its jobs.  The objective is to minimize the maximum machine cost among all schedules with minimum total completion time. We show that a job assignment admits a schedule with minimum total completion time if and only if, for each distinct processing time $v$, any two machines differ by at most one in the number of jobs with processing times at least $v$. Based on this characterization, we develop a polynomial-time  approximation scheme (PTAS) for arbitrary processing times and an efficient PTAS (EPTAS) for a fixed number of distinct processing times.

\vspace{2mm}\noindent\textbf{Keywords}\quad
Identical parallel machines, assignment costs, total completion time, maximum machine cost, approximation schemes.
\end{abstract}

\section{Introduction}
\label{sec:intro}
In parallel machine scheduling, the choice of a machine for each
job can affect both job completion times and assignment costs
\citep{LeungLeePinedo2012,LiZhangLeungYang2016,KononovKovalyovLin2019,LiOu2024,LiOu2025}. On identical parallel machines, two schedules with minimum total
completion time may incur the same total assignment cost yet differ in the largest total cost incurred on any one machine. \citet{LeeEtAl2014} studied the problem of minimizing this maximum machine cost among all schedules with minimum total completion time. In this paper, we consider the additive case of their model, in which assigning a job to a machine incurs a per-job machine cost plus a job-dependent cost that may vary even among jobs with equal processing times.

\subsection{Model}
\label{subsec:notation}
Let $\mathcal J=\{1,\ldots,n\}$ and $\mathcal M=\{M_1,\ldots,M_m\}$
denote the sets of jobs and identical parallel machines, respectively,
where $n,m\ge1$. The jobs are independent and available at time zero.
Each job $j$ has processing time $p_j>0$ and must be processed
nonpreemptively on a single machine. Each machine can process at most
one job at a time. Assigning job $j$ to $M_i$ incurs a cost of $a_i+c_j$, where
$a_i\ge0$ is the per-job charge on $M_i$ and $c_j\ge0$ is the
job-dependent cost. The objective is to determine a schedule that minimizes the maximum
machine cost (MMC) among all schedules with minimum total completion
time. Here, total completion time is the sum of the job completion
times, and the cost of a machine is the sum of the assignment costs
of its jobs. This scheduling problem is denoted by
$\operatorname{LEX}(\sum C_j,\operatorname{MMC})$ in the literature
\citep{LeeEtAl2014}.

Without loss of generality, we index the jobs and machines so that $p_1\ge\cdots\ge p_n$ and
$a_1\le\cdots\le a_m$. For $A\subseteq\mathcal J$, let
$c(A)=\sum_{j\in A}c_j$, with $c(\varnothing)=0$. For any fixed assignment of jobs to machines, applying the
shortest processing time (SPT) rule on each machine minimizes
total completion time without affecting assignment costs.
We therefore assume that each machine processes its assigned
jobs consecutively from time zero in nondecreasing order of
processing time, with ties broken in favor of the job with
the larger index. Let $\mathcal S$ denote the set of all
such schedules. Under this convention, a schedule
$\sigma\in\mathcal S$ is uniquely determined by an ordered
partition $(B_1,\ldots,B_m)$ of $\mathcal J$, where $B_i$
is the set of jobs assigned to $M_i$ and may be empty.
Let $C_j(\sigma)$ denote the completion time of job $j$
in $\sigma$. The total assignment cost on
$M_i$ is $Z_i(\sigma)=a_i|B_i|+c(B_i)$, and the maximum machine cost
is $Z(\sigma)=\max_{1\le i\le m}Z_i(\sigma)$. Denote the minimum
total completion time by
$\sum C_j^*=\min_{\sigma\in\mathcal S}\sum_{j=1}^n C_j(\sigma)$, and
let $\mathcal S^*=\{\sigma\in\mathcal S\mid \sum_{j=1}^n C_j(\sigma)=\sum C_j^*\}$.
The optimal maximum machine cost over $\mathcal S^*$ is
$Z^*=\min_{\sigma\in\mathcal S^*}Z(\sigma)$.

Let $\alpha,\beta\ge1$. Following \citet{LeeEtAl2014}, we call
a polynomial-time algorithm an $(\alpha,\beta)$-approximation
algorithm for this problem if, for every instance, it returns
a schedule $\sigma\in\mathcal S$ satisfying
$\sum_{j=1}^n C_j(\sigma)\le\alpha\sum C_j^*$ and
$Z(\sigma)\le\beta Z^*$. When $\alpha=1$, the first inequality
implies that $\sigma\in\mathcal S^*$. A polynomial-time approximation scheme (PTAS) for a
minimization problem is a family of algorithms
$\{\mathcal A_\epsilon\mid\epsilon>0\}$ such that, for
each fixed $\epsilon>0$, $\mathcal A_\epsilon$ runs in
polynomial time and returns, for every instance, a feasible
solution of value at most $(1+\epsilon)$ times the optimal
value. A PTAS is called an efficient PTAS (EPTAS) if the
running time of $\mathcal A_\epsilon$ is bounded by
$f(1/\epsilon)$ times a polynomial in the input size,
where $f$ is a computable function and the polynomial is
independent of $\epsilon$. A PTAS is called a fully
polynomial-time approximation scheme (FPTAS) if its
running time is polynomial in both the input size and
$1/\epsilon$.

\subsection{Related work}
\label{subsec:related}
On identical parallel machines, the SPT rule minimizes the total
completion time by considering the jobs in nondecreasing order of
processing time and assigning each job to the earliest available
machine \citep{ConwayMaxwellMiller1967,BrunoCoffmanSethi1974}.
\citet{LeungLeePinedo2012} studied the scheduling problems
$\operatorname{LEX}(\sum C_j,\operatorname{TMC})$ and
$\operatorname{LEX}(C_{\max},\operatorname{TMC})$, in which the
primary objective is to minimize the total completion time or the
makespan $C_{\max}$, respectively, and the secondary objective is to
minimize the total machine cost (TMC), defined as the sum of the
assignment costs of all jobs. They gave a polynomial-time algorithm
for $\operatorname{LEX}(\sum C_j,\operatorname{TMC})$ on unrelated
parallel machines with arbitrary assignment costs. For
$\operatorname{LEX}(C_{\max},\operatorname{TMC})$ on identical
parallel machines with additive assignment costs, \citet{LeeEtAl2014}
proposed an $(r+1,1)$-approximation algorithm, where $r\in(1,2)$ is
the approximation ratio of an algorithm for $P\parallel C_{\max}$.
\citet{KononovKovalyovLin2019} improved this result by developing a
$(3r/2,1)$-approximation algorithm. In contrast to
$\operatorname{LEX}(\sum C_j,\operatorname{TMC})$,
\citet{LeeEtAl2014} showed that
$\operatorname{LEX}(\sum C_j,\operatorname{MMC})$ is strongly
NP-hard even on identical parallel machines. They proposed heuristic
H1 for the special case $a_1=\cdots=a_m=0$ and heuristic H2 for
general additive assignment costs $a_i+c_j$. In their respective
settings, both heuristics run in $O(n\log n)$ time when $m\le n$
and are $(1,2-1/m)$-approximation algorithms. 

Parallel machine scheduling problems involving total processing costs
have also received considerable attention.
\citet{LiZhangLeungYang2016} introduced a green manufacturing model
in which processing job $j$ on machine $M_i$ incurs a cost
$\ell_i p_j$, where $\ell_i>0$ is the processing cost per unit time
on $M_i$. They studied the problems of minimizing the total
completion time and minimizing the makespan, each subject to an upper
bound $\widehat U$ on the total processing cost $U$. In the
three-field notation, these two problems are denoted by
$P\mid U\le\widehat U\mid\sum C_j$ and
$P\mid U\le\widehat U\mid C_{\max}$, respectively. For
$P\mid U\le\widehat U\mid\sum C_j$, \citet{LiZhangLeungYang2016}
proposed a heuristic based on the SPT rule, and
\citet{LiXieZhaoChenZhou2025} subsequently proved that the problem is
NP-hard even for two machines. For $P\mid U\le\widehat U\mid C_{\max}$,
\citet{LiZhangLeungYang2016} and \citet{JiangEtAl2023}
presented approximation algorithms with approximation
ratios of $2$ and $(\sqrt{33}+1)/4$, respectively.
\citet{LiOu2024} developed a $(4/3+\epsilon)$-approximation
algorithm running in $O(n\log n/\epsilon)$ time for any
fixed $\epsilon>0$, together with a PTAS for arbitrary $m$
and a fully polynomial-time approximation scheme (FPTAS)
for fixed $m$. For uniform parallel machines,
\citet{LiChenKovalyovOu2025} developed a combinatorial
$2$-approximation algorithm for minimizing the makespan
subject to an upper bound on the total processing cost.
For identical parallel machines, they presented approximation
schemes for three special cases in which the processing
cost matrix has constant rank. For processing costs of
the form $\ell_i p_j$, \citet{JiangEtAl2023} also studied
the problem of minimizing the total processing cost subject
to a common deadline. Assuming that sufficiently many
machines are available, they presented an approximation
algorithm with an approximation ratio of $(2+\gamma)/3$,
where $\gamma=\max_i\ell_i/\min_i\ell_i$. For this problem
with $n$ jobs and $n$ machines, \citet{LiOu2025} improved
the approximation ratio to $1+(\gamma-1)\epsilon$ for any
fixed $\epsilon\in(0,1/3]$. They further developed a
linear-time PTAS for fixed $\gamma$ and proved that no
polynomial-time algorithm with a constant approximation
ratio exists for unbounded $\gamma$ unless
$\mathrm{P}=\mathrm{NP}$.

When $a_1=\cdots=a_m=0$ and $c_j=p_j$ for all $j\in\mathcal J$,
the maximum machine cost equals the makespan. In this case,
$\operatorname{LEX}(\sum C_j,\operatorname{MMC})$ reduces to
the problem of minimizing the makespan among all schedules with
minimum total completion time, denoted by
$\operatorname{LEX}(\sum C_j,C_{\max})$. 
The preemptive problem can be solved in $O(n\log n)$ time
\citep{LeungYoung1989}, whereas the nonpreemptive problem
is NP-hard even for two machines
\citep{EckPinedo1993}. For the nonpreemptive problem, \citet{GuptaHo2001} and
\citet{LinLiao2004} developed exact algorithms for two machines
and an arbitrary number of machines, respectively.
\citet{GuptaRuizTorres2000} derived lower bounds on the optimal
makespan and proposed several heuristics. For two machines,
\citet{EckPinedo1993} proposed the LPT$^*$ algorithm, which runs
in $O(n\log n)$ time and has a tight approximation ratio of
$28/27$. For an arbitrary number of machines,
\citet{CoffmanSethi1976} proposed the longest decreasing (LD)
algorithm and conjectured that its approximation ratio is
$(5m-2)/(4m-1)$. \citet{RaviTuncelHuang2016} constructed a family
of instances attaining this ratio for every $m\ge2$, and
\citet{RaviTuncel2020} subsequently proved the conjecture.
\citet{JiangLeePinedo2023} studied the simultaneous approximation
of makespan and total completion time without giving priority to either objective. The approximation ratio for each objective is measured with respect to its minimum value over all feasible schedules.

When all jobs have the same processing time and
$a_1=\cdots=a_m=a$, the problem reduces to makespan
minimization on identical parallel machines with capacity
constraints. Let $n=mk+r$, where $0\le r<m$. A schedule
$\sigma\in\mathcal S$ minimizes total completion time if
and only if $r$ machines receive $k+1$ jobs each and the
remaining $m-r$ machines receive $k$ jobs each. Since the
machines are interchangeable, we may set the capacities
of the first $r$ machines to $k+1$ and those of the
remaining machines to $k$. These capacities sum to $n$
and hence must all be attained. With $a+c_j$ as the
processing time of job $j$, the load on each machine
equals its total assignment cost in the original problem.
For makespan minimization on identical parallel machines
with arbitrary machine capacities, \citet{ChenJansenLuoZhang2016}
developed an EPTAS with running time
$f(1/\epsilon)+O(n\log n\log\log n)$.

e next consider the case in which $a_1=\cdots=a_m=0$
and both the processing times $p_j$ and the job-dependent
costs $c_j$ are arbitrary.  Since
$Z_i(\sigma)=c(B_i)$ for each machine $M_i$, minimizing the
maximum machine cost alone is equivalent to the classical
makespan minimization problem $P\parallel C_{\max}$ with
processing time $c_j$ for job $j$. For this problem,
\citet{HochbaumShmoys1987} developed a PTAS and
\citet{JansenKleinVerschae2020} presented an EPTAS.

To describe the restrictions on job assignments imposed by
the requirement of minimum total completion time, consider
a list of the jobs in nonincreasing order of their processing
times $p_j$. Divide the list into $q=\lceil n/m\rceil$
consecutive groups, called \emph{ranks}, each containing $m$
jobs except possibly the last. As observed by
\citet{LeeEtAl2014}, different orderings of jobs with equal
processing times may yield different partitions into ranks.
Suppose that $p_{hm}>p_{hm+1}$ for $h=1,\ldots,q-1$.
Then all jobs with the same processing time belong to the
same rank, and the partition into ranks is unique. Under
this assumption, a schedule $\sigma\in\mathcal S$ belongs
to $\mathcal S^*$ if and only if each machine receives at
most one job from each rank
\citep{EckPinedo1993,LeeEtAl2014}. Thus, treating each rank
as a bag and taking $c_j$ as the processing time of job $j$
reduces this special case of
$\operatorname{LEX}(\sum C_j,\operatorname{MMC})$ to
makespan minimization on identical parallel machines with
bag constraints, denoted by $P\mid\mathrm{bag}\mid C_{\max}$
\citep{PageSolisOba2020}. For this problem,
\citet{DasWiese2017} developed a PTAS and
\citet{GrageJansenKlein2019} subsequently presented an EPTAS.

When $n=mq$ and jobs with equal processing times belong to
the same rank, the reduction to
$P\mid\mathrm{bag}\mid C_{\max}$ extends to general additive
assignment costs $a_i+c_j$. In every schedule
$\sigma\in\mathcal S^*$, each machine $M_i$ receives exactly
one job from each of the $q$ ranks, and hence
$Z_i(\sigma)=qa_i+c(B_i)$. To account for the terms $qa_i$,
we introduce an additional bag of $m$ auxiliary jobs with
processing times $qa_1,\ldots,qa_m$. Since all $q+1$ bags
have size $m$, each machine receives exactly one job from
each rank and one auxiliary job in any feasible assignment.
We may therefore label the machines so that $M_i$ receives
auxiliary job $i$ for $i=1,\ldots,m$. Applying the SPT rule
to the original jobs on each machine with their original
processing times yields a schedule $\sigma\in\mathcal S^*$
in which the total assignment cost $Z_i(\sigma)$ equals the
load on $M_i$ in the transformed instance. Conversely, any
schedule $\sigma\in\mathcal S^*$ can be extended to a feasible assignment with maximum load $Z(\sigma)$ by assigning auxiliary job $i$ to $M_i$ for each $i$. Thus, the EPTAS of \citet{GrageJansenKlein2019} applies to this special case for an arbitrary number of ranks. In both reductions, jobs with zero processing times in the transformed instance
may be temporarily omitted. Since each bag contains at most
$m$ jobs, its omitted jobs can subsequently be assigned to
distinct machines that have received no other job from that
bag, without increasing the makespan.

The $q+1$ bags in the preceding reduction can also be viewed
as the levels of the multi-level bottleneck assignment problem
introduced by \citet{CarraresiGallo1984}. Each level contains
$m$ jobs, with the weight of each job equal to its processing
time in the transformed instance. Since any job at one level
can be matched with any job at the next level, the resulting
instance is complete. The objective is to partition the jobs
into $m$ disjoint $(q+1)$-tuples, each containing one job
from each level, so as to minimize the maximum total weight
of a tuple. For the complete case, \citet{Hsu1984} and
\citet{CoffmanYannakakis1984} developed algorithms with
approximation ratios of $2-1/m$ and $3/2-1/(2m)$,
respectively. \citet{DokkaKouvelaSpieksma2012} showed that
the complete case is strongly NP-hard even for three levels
and developed a PTAS for any fixed number of levels.

\subsection{Main contributions}
\label{subsec:contributions}

We first characterize the schedules with minimum total
completion time in terms of the numbers of jobs with
processing times at least $v$ assigned to each machine,
where $v$ ranges over all distinct processing times. This
characterization does not require a prescribed partition
of the jobs into ranks. Based on this characterization,
we develop a PTAS for
$\operatorname{LEX}(\sum C_j,\operatorname{MMC})$ with
additive assignment costs and arbitrary processing times.
For any fixed $\epsilon>0$, the proposed scheme attains
the minimum total completion time and achieves an
approximation ratio of $1+\epsilon$ for the maximum machine
cost. For $0<\epsilon<1-1/m$, this ratio is strictly smaller
than the tight bound of $2-1/m$ for heuristic H2 of
\citet{LeeEtAl2014}. Heuristic H2, however, runs in
$O(n\log n)$ time when $m\le n$. When the number $H$ of
distinct processing times is fixed, we further develop an
EPTAS. We also show that, for every fixed $H\ge1$, the
problem remains strongly NP-hard and admits no FPTAS
unless $\mathrm{P}=\mathrm{NP}$, even when
$a_1=\cdots=a_m=0$.

The remainder of this paper is organized as follows.
Section~\ref{sec:framework} establishes the characterization of
$\mathcal S^*$. Section~\ref{sec:preparation} introduces the dual
approximation framework and cost-rounding scheme.
Sections~\ref{sec:additive} and~\ref{sec:eptas} develop the PTAS for
arbitrary processing times and the EPTAS for fixed $H$, respectively,
and Section~\ref{sec:conclusion} concludes with remarks and open
questions.

\section{Schedules with minimum total completion time}
\label{sec:framework}
Let $v_1>\cdots>v_H>0$ denote the distinct processing times and set $v_{H+1}=0$. For $\ell=1,\ldots,H$, let
$\mathcal E_\ell=\{j\in\mathcal J\mid p_j=v_\ell\}$,
$\mathcal J_\ell=\{j\in\mathcal J\mid p_j\ge v_\ell\}$, and
$N_\ell=|\mathcal J_\ell|$. Since $p_1\ge\cdots\ge p_n$, we have $\mathcal J_\ell=\{1,\ldots,N_\ell\}$. For a schedule $\sigma=(B_1,\ldots,B_m)\in\mathcal S$, let
$u_{i\ell}=|B_i\cap\mathcal J_\ell|$ ($1\le i\le m$, $1\le\ell\le H$) denote the number of jobs on $M_i$ with processing time at least $v_\ell$.

\begin{lemma}
\label{lem:completion-time}
For any schedule $\sigma=(B_1,\ldots,B_m)\in\mathcal S$, the total
completion time is
\begin{equation}
 \sum_{j=1}^n C_j(\sigma)
 =\sum_{\ell=1}^H (v_\ell-v_{\ell+1})
   \sum_{i=1}^m \frac{u_{i\ell}(u_{i\ell}+1)}{2}.
 \label{eq:flowtime-decomposition}
\end{equation}
\end{lemma}

\begin{proof}
For each $r\in\{1,\ldots,H\}$ and each job $j\in\mathcal E_r$, we
have $p_j=v_r=\sum_{s=r}^H(v_s-v_{s+1})$. Fix
$\ell\in\{1,\ldots,H\}$. The term $v_\ell-v_{\ell+1}$ corresponding
to $s=\ell$ appears in this sum if and only if $r\le\ell$, or
equivalently, $j\in\mathcal J_\ell$. On machine $M_i$
($1\le i\le m$), all jobs in $B_i\setminus\mathcal J_\ell$ are
processed before those in $B_i\cap\mathcal J_\ell$ under the SPT
rule, so this term does not contribute to the completion time of
any job in $B_i\setminus\mathcal J_\ell$. For $1\le t\le u_{i\ell}$,
the completion time of the $t$th job of $B_i\cap\mathcal J_\ell$
processed on $M_i$ equals the sum of the processing times of all
jobs in $B_i\setminus\mathcal J_\ell$, the preceding $t-1$ jobs of
$B_i\cap\mathcal J_\ell$, and that job itself. Exactly $t$ of these
jobs belong to $\mathcal J_\ell$, so $v_\ell-v_{\ell+1}$ contributes
$t(v_\ell-v_{\ell+1})$ to the completion time of that job. Hence
the total contribution of $v_\ell-v_{\ell+1}$ to
$\sum_{j\in B_i} C_j(\sigma)$ is
\[
 \sum_{t=1}^{u_{i\ell}} t(v_\ell-v_{\ell+1})
 =(v_\ell-v_{\ell+1})\frac{u_{i\ell}(u_{i\ell}+1)}{2}.
\]
Summing over $i=1,\ldots,m$ and $\ell=1,\ldots,H$ yields
\eqref{eq:flowtime-decomposition}.
\end{proof}

\begin{theorem}
\label{thm:characterization}
A schedule $\sigma\in\mathcal S$ belongs to $\mathcal S^*$ if and
only if, for each $\ell$, the numbers of jobs from $\mathcal J_\ell$
on any two machines differ by at most one, i.e.,
\begin{equation}
 \left\lfloor\frac{N_\ell}{m}\right\rfloor
 \le |B_i\cap\mathcal J_\ell|\le
 \left\lceil\frac{N_\ell}{m}\right\rceil, 
 \quad 1\le i\le m,\ 1\le\ell\le H.
 \label{eq:prefix-balance}
\end{equation}
\end{theorem}

\begin{proof}
Fix $\ell$ and write $N_\ell=km+r$, where $k$ and $r$ are integers
and $0\le r<m$. Consider the inner sum in
\eqref{eq:flowtime-decomposition} over all nonnegative
integer vectors $(u_{1\ell},\ldots,u_{m\ell})$ with sum $N_\ell$.
If two entries $x$ and $y$ satisfy $x\ge y+2$, replacing them by
$x-1$ and $y+1$ decreases the inner sum by $x-y-1>0$. Hence the
entries of a minimizing vector differ by at most one. As they sum
to $km+r$, exactly $r$ entries equal $k+1$ and the remaining $m-r$
equal $k$. Conversely, every vector with sum $N_\ell$ satisfying
\eqref{eq:prefix-balance} for this $\ell$ is a permutation of a
minimizing vector and hence attains the minimum.

To show that all $H$ inner sums can be minimized simultaneously,
assign job $hm+i$ to machine $M_i$ for each $i=1,\ldots,m$ and
each nonnegative integer $h$ such that $hm+i\le n$. Let
$\sigma^\circ$ denote the resulting schedule. Since
$\mathcal J_\ell=\{1,\ldots,N_\ell\}$, each machine receives
either $\lfloor N_\ell/m\rfloor$ or $\lceil N_\ell/m\rceil$
jobs from $\mathcal J_\ell$. Thus $\sigma^\circ$ satisfies
\eqref{eq:prefix-balance} for every $\ell$. Since all coefficients
$v_\ell-v_{\ell+1}$ in \eqref{eq:flowtime-decomposition} are
positive, a schedule minimizes total completion time if and only
if it satisfies \eqref{eq:prefix-balance}.
\end{proof}

For any schedule $\sigma\in\mathcal S^*$, there exists a
partition into ranks such that the jobs in each rank are
assigned to distinct machines. To establish this result,
arrange the jobs assigned to each machine in a separate row
in nonincreasing order of processing time. For any two
consecutive columns $h$ and $h+1$, let $v_\ell$ denote the
largest processing time in column $h+1$. Since at least one
row contains $h+1$ or more jobs from $\mathcal J_\ell$,
\eqref{eq:prefix-balance} implies that every row contains
at least $h$ such jobs. Consequently, column $h$ contains
$m$ jobs, each with processing time at least $v_\ell$.
The columns thus form a partition into ranks consistent
with $\sigma$. When jobs with equal processing times belong
to different ranks, the partition into ranks may depend on
$\sigma$. Since each $\mathcal J_\ell$ contains either all
or none of the jobs of any given processing time, the
bounds in \eqref{eq:prefix-balance} are independent of the
ordering of jobs with equal processing times.

\section{Dual approximation and cost rounding}
\label{sec:preparation}

For a given target value $T>0$, Theorem~\ref{thm:characterization}
implies that $Z^*\le T$ if and only if there exists a schedule
$\sigma=(B_1,\ldots,B_m)\in\mathcal S$ satisfying
\eqref{eq:prefix-balance} and $a_i|B_i|+c(B_i)\le T$ for all
$1\le i\le m$.
Both approximation schemes in Sections~\ref{sec:additive}
and~\ref{sec:eptas} follow the dual approximation approach of
\citet{HochbaumShmoys1987}. They perform a binary search on $T$
and, at each step, relax the bounds on the machine costs while
enforcing \eqref{eq:prefix-balance} exactly. Consequently, every
schedule they return belongs to $\mathcal S^*$.

Two special cases can be solved directly. If $m=1$, the SPT
rule yields an optimal schedule. If $n\le m$, then
$\sum C_j^*=\sum_{j=1}^n p_j$, since all jobs can start at
time zero. A schedule in $\mathcal S$ attains this minimum
if and only if the jobs are assigned to distinct machines.
Let $j_1,\ldots,j_n$ be an ordering of the jobs such that
$c_{j_1}\ge\cdots\ge c_{j_n}$, and consider any schedule
$\sigma\in\mathcal S^*$. For each $i=1,\ldots,n$, the jobs
$j_1,\ldots,j_i$ are assigned to $i$ distinct machines.
Hence at least one of these jobs, say $j_k$ with $k\le i$,
is assigned to a machine $M_h$ with $h\ge i$. It follows
that $Z(\sigma)\ge a_h+c_{j_k}\ge a_i+c_{j_i}$. Since this
holds for every $i=1,\ldots,n$ and every
$\sigma\in\mathcal S^*$, we have
$Z^*\ge\max_{1\le i\le n}\{a_i+c_{j_i}\}$. Assigning job
$j_i$ to $M_i$ for $i=1,\ldots,n$ yields a schedule in
$\mathcal S^*$ that attains this lower bound.

\subsection{Binary search for the maximum machine cost}
\label{subsec:threshold-search}

Henceforth, we assume that $n>m\ge2$ and let $q=\lceil n/m\rceil\ge2$.
By \eqref{eq:prefix-balance} with $\ell=H$, every schedule in $\mathcal S^*$ assigns $q-1$ or $q$ jobs to each
machine. Let
$c_{\max}=\max_{j\in\mathcal J}c_j$, and let $\sigma^\circ$ be the
schedule constructed in the proof of
Theorem~\ref{thm:characterization}. Define
$L=\max\{c_{\max},(q-1)a_m\}$ and $U=Z(\sigma^\circ)$.
Since each job $j$ incurs an assignment cost of at least $c_j$ and
machine $M_m$ receives at least $q-1$ jobs in every schedule in
$\mathcal S^*$, we have $Z^*\ge L$. Moreover,
$\sigma^\circ\in\mathcal S^*$ implies $Z^*\le U$. In $\sigma^\circ$, each machine receives at most $q$ jobs, each
with assignment cost at most $a_m+c_{\max}$. Hence $U\le
q(a_m+c_{\max})$. Since $q\ge2$, we have $qa_m\le2(q-1)a_m\le2L$.
It follows that
\[
 L\le Z^*\le U\le q(a_m+c_{\max})\le(q+2)L.
\]
If $L=0$, then $U=0$ and $\sigma^\circ$ is optimal. We therefore
assume that $L>0$ in what follows.

It suffices to consider $0<\epsilon\le1$, since for $\epsilon>1$ we
can apply the approximation scheme with $\epsilon=1$. Let
$\theta\ge0$ be a parameter whose value depends on the scheme, and
set $Q=\lceil 2(\theta+1)/\epsilon\rceil$ and $\delta=1/Q$.
The binary search uses a \emph{relaxed decision procedure}
$\mathbf B$. Given a target value $T>0$, the call $\mathbf B(T)$
either returns a schedule or reports failure. We require $\mathbf B$
to satisfy the following two properties for every $T>0$.
\begin{enumerate}[label=(P\arabic*),leftmargin=3.4em,itemsep=1pt]
\item If $Z^*\le T$, then $\mathbf B(T)$ returns a schedule.
\item If $\mathbf B(T)$ returns a schedule $\sigma$, then
$\sigma\in\mathcal S^*$ and $Z(\sigma)\le(1+\theta\delta)T$.
\end{enumerate}

Algorithm~\ref{alg:search} performs a binary search over an
interval $[L',U']$, initialized to $[L,U]$, with $\sigma^\circ$
as the initial schedule. By (P1), if $\mathbf B(T)$ reports
failure, then $T<Z^*$. However, $\mathbf B(T)$ may return a
schedule $\sigma$ even when $T<Z^*$, and (P2) guarantees only
that $Z^*\le Z(\sigma)\le(1+\theta\delta)T$. Consequently, the
right endpoint $U'$ need not be an upper bound on $Z^*$. Instead,
throughout the search, the algorithm maintains $L'\le Z^*$ and a
schedule $\hat\sigma\in\mathcal S^*$ satisfying
$Z(\hat\sigma)\le(1+\theta\delta)U'$.

\begin{algorithm}[!htbp]
\small\linespread{1.10}\selectfont
\caption{Binary search using the relaxed decision procedure
$\mathbf B$}
\label{alg:search}
\begin{algorithmic}[1]
\Require An instance of $\operatorname{LEX}(\sum C_j,\operatorname{MMC})$
in which $n>m\ge2$, parameters $0<\epsilon\le1$ and $\theta\ge0$,
and a relaxed decision procedure $\mathbf B$ satisfying (P1) and (P2).
\Ensure A schedule $\hat\sigma\in\mathcal S^*$ satisfying
$Z(\hat\sigma)\le(1+\epsilon)Z^*$.

\State $q\gets\lceil n/m\rceil$,
$c_{\max}\gets\max_{j\in\mathcal J}c_j$, and
$L\gets\max\{c_{\max},(q-1)a_m\}$.
\State $Q\gets\lceil 2(\theta+1)/\epsilon\rceil$ and
$\delta\gets 1/Q$.

\For{$i=1,\ldots,m$}
    \State $B_i^\circ\gets
    \{hm+i\mid h\in\{0,\ldots,q-1\},\ hm+i\le n\}$.
    \State Schedule the jobs in $B_i^\circ$ on $M_i$
    according to the SPT rule.
\EndFor

\State Let $\sigma^\circ=(B_1^\circ,\ldots,B_m^\circ)$
be the resulting schedule.
\State $U\gets\max_{1\le i\le m}
\bigl(a_i|B_i^\circ|+c(B_i^\circ)\bigr)$.

\If{$L=0$}
    \State \Return $\sigma^\circ$.
\EndIf

\State $L'\gets L$, $U'\gets U$, and $\hat\sigma\gets\sigma^\circ$.

\While{$U'-L'>\delta L$}
    \State $T\gets(L'+U')/2$.
    \State Call $\mathbf B(T)$.
    \If{$\mathbf B(T)$ reports failure}
        \State $L'\gets T$.
    \Else
        \State Let $\sigma$ be the schedule returned by
        $\mathbf B(T)$.
        \State $U'\gets T$ and $\hat\sigma\gets\sigma$.
    \EndIf
\EndWhile

\State \Return $\hat\sigma$.
\end{algorithmic}
\end{algorithm}

\begin{lemma}
\label{lem:threshold-search}
If $\mathbf B$ satisfies \textup{(P1)} and \textup{(P2)}
for every $T>0$, then Algorithm~\ref{alg:search} makes
$O(\log(qQ))$ calls to $\mathbf B$ and returns a schedule
$\hat\sigma\in\mathcal S^*$ satisfying
$Z(\hat\sigma)\le(1+\epsilon)Z^*$.
\end{lemma}

\begin{proof}
If $L=0$, then $U=Z^*=0$, and the algorithm returns
$\sigma^\circ$ without calling $\mathbf B$. Assume that $L>0$.
Since each call to $\mathbf B$ halves the length of the search
interval, after $k$ calls we have
$U'-L'=(U-L)/2^k\le(q+1)L/2^k$. Thus, at most
$\lceil\log_2((q+1)Q)\rceil=O(\log(qQ))$ calls are required to
satisfy the stopping condition $U'-L'\le\delta L=L/Q$. Since
$L\le Z^*$ and $L'$ is updated to $T$ only when $\mathbf B(T)$
reports failure, it follows from (P1) that $L'\le Z^*$
throughout the search. Initially,
$\hat\sigma=\sigma^\circ\in\mathcal S^*$ and
$Z(\hat\sigma)=U'\le(1+\theta\delta)U'$. Whenever $U'$ is
updated to $T$, the algorithm sets $\hat\sigma$ to the
schedule returned by $\mathbf B(T)$. Hence, by (P2),
throughout the search we have $\hat\sigma\in\mathcal S^*$ and
\[
 L'\le Z^*\le Z(\hat\sigma)\le(1+\theta\delta)U'.
\]
At termination, $U'\le L'+\delta L\le(1+\delta)Z^*$. Since
$\delta\le1$ and $2(\theta+1)\delta\le\epsilon$, we obtain
\[
 Z(\hat\sigma)
 \le (1+\theta\delta)(1+\delta)Z^*
 \le \bigl(1+2(\theta+1)\delta\bigr)Z^*
 \le (1+\epsilon)Z^*.\qedhere
\]
\end{proof}

\subsection{Rounding the assignment costs}
\label{subsec:additive-parameters}
For a given target value $T>0$, the relaxed decision procedures in Sections~\ref{sec:additive} and~\ref{sec:eptas} both report failure
if $T<L$, since $L\le Z^*$. We may therefore assume that $T\ge L$, which implies $c_{\max}\le T$ and $(q-1)a_m\le T$. We classify jobs according to their job-dependent costs. Job $j$ is \emph{large} if $c_j>\delta T$ and \emph{small} otherwise. Let $\mathcal J_{\mathrm L}$ and $\mathcal J_{\mathrm S}$ denote the
two sets, respectively.

By \eqref{eq:prefix-balance} with $\ell=H$, every schedule
in $\mathcal S^*$ assigns at most $q$ jobs to each machine.
We round the per-job charge $a_i$ up to a multiple of
$\delta T/q$ by setting
\begin{equation}
 t_i=\left\lceil\frac{qa_i}{\delta T}\right\rceil,\quad
 \bar a_i=\frac{t_i\delta T}{q},\quad 1\le i\le m.
 \label{eq:round-machine}
\end{equation}
Then $a_i\le\bar a_i<a_i+\delta T/q$.  Since $q\ge2$ and $(q-1)a_m\le T$, we have
$qa_i\le qa_m\le2(q-1)a_m\le2T$ and hence $0\le t_i\le2Q$.
For $t=0,\ldots,2Q$, let
$\mathcal M_t=\{M_i\in\mathcal M\mid t_i=t\}$
denote the set of machines with rounded per-job charge
$t\delta T/q$.

In any schedule $\sigma$ with $Z(\sigma)\le T$, each machine
receives at most $Q-1$ large jobs, since $c_j>\delta T$
for every large job $j$ and $Q\delta T=T$. We round the
cost of each large job up to a multiple of $\delta^2 T$
by setting
\begin{equation}
 s_j=\left\lceil\frac{c_j}{\delta^2 T}\right\rceil,\quad
 \bar c_j=s_j\delta^2 T,\quad j\in\mathcal J_{\mathrm L}.
 \label{eq:round-large}
\end{equation}
Then $c_j\le\bar c_j<c_j+\delta^2 T$ for each large job $j$. Let $K=Q^2$. Since $\delta T<c_j\le c_{\max}\le T$ for
each large job $j$, we have $Q+1\le s_j\le K$.
For $s=1,\ldots,K$, let
$\mathcal W_s=\{j\in\mathcal J_{\mathrm L}\mid s_j=s\}$
denote the set of large jobs with rounded cost $s\delta^2 T$.
Thus $\mathcal W_s=\varnothing$ for $1\le s\le Q$.

For small jobs, we use a finer rounding unit to control
the cumulative rounding error. Since each machine receives
at most $q$ small jobs in any schedule in $\mathcal S^*$,
we set $\lambda=\delta^2 T/q$ and define
\begin{equation}
 \widetilde c_j=\left\lceil\frac{c_j}{\lambda}\right\rceil,
 \quad
 \bar c_j=\lambda\widetilde c_j,\quad
 j\in\mathcal J_{\mathrm S}.
 \label{eq:round-small}
\end{equation}
Then $c_j\le\bar c_j<c_j+\lambda$, so the total rounding
error for the small jobs on each machine is at most
$q\lambda=\delta^2 T$. Since $0\le c_j\le\delta T=qQ\lambda$,
we have $0\le\widetilde c_j\le qQ$ and
$\bar c_j\le\delta T$. For any $A\subseteq\mathcal J$, let
$\bar c(A)=\sum_{j\in A}\bar c_j$. In particular, for any
$A\subseteq\mathcal J_{\mathrm S}$, the quantity
$\bar c(A)/\lambda$ is an integer between $0$ and $nqQ$.

\begin{lemma}
\label{lem:round}
Let $B\subseteq\mathcal J$ satisfy $|B|\le q$ and
$|B\cap\mathcal J_{\mathrm L}|\le Q-1$. Then, for each
machine $M_i$,
\[
 a_i|B|+c(B)\le\bar a_i|B|+\bar c(B)
 \le a_i|B|+c(B)+2\delta T.
\]
In particular, if $a_i|B|+c(B)\le T$, then
$\bar a_i|B|+\bar c(B)\le(1+2\delta)T$.
\end{lemma}

\begin{proof}
By the above bounds on the rounding errors, we have
\[
\begin{aligned}
 0 &\le |B|(\bar a_i-a_i)+\bar c(B)-c(B)\\
   &\le |B|\frac{\delta T}{q}
       +|B\cap\mathcal J_{\mathrm L}|\delta^2 T
       +|B\cap\mathcal J_{\mathrm S}|\lambda\\
   &\le \delta T+(Q-1)\delta^2 T+q\lambda\\
   &=2\delta T,
\end{aligned}
\]
where the last equality follows from $q\lambda=\delta^2 T$
and $Q\delta=1$.
\end{proof}

\section{A PTAS for arbitrary processing times}
\label{sec:additive}

In this section, we construct a relaxed decision procedure
$\mathbf B$ satisfying \textup{(P1)} and \textup{(P2)} with
$\theta=3$. Accordingly, we set $Q=\lceil 8/\epsilon\rceil$
and $\delta=1/Q$. For a given target value $T\ge L$, we use
dynamic programming to assign jobs to groups of machines with
the same configuration. For each group, the dynamic program
imposes lower and upper bounds on the number of jobs from
each set $\mathcal J_\ell$ and limits the average rounded cost
per machine to $(1+2\delta)T$. The main difficulty is to
distribute the jobs within each group so that every machine
satisfies \eqref{eq:prefix-balance} and incurs a rounded
assignment cost of at most $(1+3\delta)T$.

\subsection{Machine configurations and group assignments}
\label{subsec:additive-descriptors}

Fix a target value $T\ge L$ and round the assignment costs as
in Section~\ref{subsec:additive-parameters}. For $\ell=1,\ldots,H$,
let $L_\ell=\lfloor N_\ell/m\rfloor$ and
$U_\ell=\lceil N_\ell/m\rceil$ denote the lower and upper bounds
in \eqref{eq:prefix-balance}, respectively. In particular,
$L_H=\lfloor n/m\rfloor$ and $U_H=q$. In any schedule
$\sigma\in\mathcal S^*$ with $Z(\sigma)\le T$, each machine
receives either $L_H$ or $U_H$ jobs, of which at most $Q-1$
are large.

A \emph{machine configuration} is a triple
$g=(t_g,b_g,\boldsymbol{\alpha}^g)$, where
$t_g\in\{0,\ldots,2Q\}$, $b_g\in\{L_H,U_H\}$, and
$\boldsymbol{\alpha}^g=(\alpha_1^g,\ldots,\alpha_K^g)$
is a vector of nonnegative integers. A machine with
configuration $g$ belongs to $\mathcal M_{t_g}$ and receives
$b_g$ jobs in total. For each $s=1,\ldots,K$, exactly
$\alpha_s^g$ of these jobs belong to $\mathcal W_s$.
We require that $\alpha_s^g\le|\mathcal W_s|$ for all $1\le s\le K$
and $\sum_{s=1}^K\alpha_s^g\le\min\{b_g,Q-1\}$. The number of small jobs assigned to a machine with
configuration $g$ is therefore
$k_g=b_g-\sum_{s=1}^K\alpha_s^g$. For a machine $M_i$ with configuration $g$, we have
$\bar a_i=t_g\delta T/q$ and
$\bar c(B_i\cap\mathcal J_{\mathrm L})
=\delta^2 T\sum_{s=1}^K s\alpha_s^g$.
To express the cost bound in Lemma~\ref{lem:round} in terms
of the small jobs, define
\begin{equation}
 R_g=(1+2\delta)T
     -\frac{b_gt_g\delta T}{q}
     -\delta^2 T\sum_{s=1}^K s\alpha_s^g.
 \label{eq:budget}
\end{equation}
Then the rounded assignment cost on $M_i$ is at most
$(1+2\delta)T$ if and only if
$\bar c(B_i\cap\mathcal J_{\mathrm S})\le R_g$. Let $\mathcal G$ be the set of all configurations $g$
with $R_g\ge0$. The number of configurations in
$\mathcal G$ satisfies
\[
 |\mathcal G|
 \le 2(2Q+1)\binom{K+Q-1}{Q-1}
 =Q^{O(Q)},
\]
where the inequality follows from
$\sum_{s=1}^K\alpha_s^g\le Q-1$ and the equality follows
from $K=Q^2$.

For each $g\in\mathcal G$, let $m_g$ denote the number of
machines with configuration $g$. Following the approach of
\citet{LiOu2025}, we enumerate all nonnegative integer
vectors $(m_g)_{g\in\mathcal G}$ satisfying
\begin{equation}
\begin{alignedat}{2}
 \sum_{g\in\mathcal G:\,t_g=t}m_g
   &=|\mathcal M_t|, &&\quad 0\le t\le 2Q,\\
 \sum_{g\in\mathcal G}m_g\alpha_s^g
   &=|\mathcal W_s|, &&\quad 1\le s\le K,\\
 \sum_{g\in\mathcal G}m_gb_g&=n.
\end{alignedat}
\label{eq:freq}
\end{equation}
By \eqref{eq:freq} and the definition of $k_g$, we have
\[
 \sum_{g\in\mathcal G}m_g=m,\quad
 \sum_{g\in\mathcal G}m_gk_g
 =n-\sum_{s=1}^K|\mathcal W_s|
 =|\mathcal J_{\mathrm S}|.
\]
Fix such a vector and let
$\mathcal G^+=\{g\in\mathcal G\mid m_g>0\}$.
For each $t=0,\ldots,2Q$, we partition $\mathcal M_t$
into groups indexed by the configurations
$g\in\mathcal G^+$ with $t_g=t$, with $m_g$ machines
in \emph{group $g$}. Such a partition exists by
\eqref{eq:freq} and can be chosen arbitrarily since
all machines in $\mathcal M_t$ have the same rounded
per-job charge.

Let $X_g$ denote the set of jobs assigned to group $g$.
We seek a partition $(X_g)_{g\in\mathcal G^+}$ of
$\mathcal J$ such that, for each $g\in\mathcal G^+$,
\begin{gather}
 |X_g\cap\mathcal J_{\mathrm S}|=m_gk_g,\qquad
 |X_g\cap\mathcal W_s|=m_g\alpha_s^g,
 \quad 1\le s\le K,
 \label{eq:part-count}\\
 m_gL_\ell\le |X_g\cap\mathcal J_\ell|\le m_gU_\ell,
 \quad 1\le\ell\le H,
 \label{eq:part-prefix}\\
 \bar c(X_g\cap\mathcal J_{\mathrm S})\le m_gR_g.
 \label{eq:part-small}
\end{gather}
By \eqref{eq:part-count}, $|X_g|=m_gb_g$. The bounds
in \eqref{eq:part-prefix} are obtained by summing
\eqref{eq:prefix-balance} over the $m_g$ machines in
group $g$. In view of \eqref{eq:budget} and
\eqref{eq:part-count}, \eqref{eq:part-small} is equivalent
to requiring that the average rounded assignment cost per
machine in group $g$ be at most $(1+2\delta)T$.
Lemma~\ref{lem:group-distribution} shows that, for any
such partition, the jobs in $X_g$ can be distributed among
the $m_g$ machines so that each machine satisfies
\eqref{eq:prefix-balance} and receives exactly $k_g$ small
jobs and $\alpha_s^g$ large jobs from each class
$\mathcal W_s$. Moreover, the total rounded cost of the
small jobs assigned to each machine is at most
$R_g+(1-1/m_g)\delta T$.

To establish \textup{(P1)}, we first derive a necessary
condition for $Z^*\le T$.

\begin{lemma}
\label{lem:completeness}
If $Z^*\le T$, then there exists a nonnegative integer
vector $(m_g)_{g\in\mathcal G}$ satisfying \eqref{eq:freq}
for which $\mathcal J$ admits a partition
$(X_g)_{g\in\mathcal G^+}$ satisfying
\eqref{eq:part-count}--\eqref{eq:part-small}.
\end{lemma}

\begin{proof}
Let $\sigma=(B_1,\ldots,B_m)\in\mathcal S^*$ be a schedule
with $Z(\sigma)\le T$. For each machine $M_i$, define
\[
 g(i)=\left(t_i,|B_i|,
       \bigl(|B_i\cap\mathcal W_s|\bigr)_{s=1}^K\right).
\]
By \eqref{eq:prefix-balance} with $\ell=H$, we have
$|B_i|\in\{L_H,U_H\}$. Since $Z_i(\sigma)\le T$, at most
$Q-1$ jobs in $B_i$ are large. By Lemma~\ref{lem:round},
we have $|B_i|\bar a_i+\bar c(B_i)\le(1+2\delta)T$.
Hence, by \eqref{eq:budget},
$R_{g(i)}\ge\bar c(B_i\cap\mathcal J_{\mathrm S})\ge0$,
and thus $g(i)\in\mathcal G$.

For each $g\in\mathcal G$, let $m_g$ denote the number
of machines $M_i$ with $g(i)=g$. Counting the machines
in each class $\mathcal M_t$, the large jobs in each
class $\mathcal W_s$, and the total number of jobs gives
\eqref{eq:freq}. For each $g\in\mathcal G^+$, let
$X_g=\bigcup_{i:\,g(i)=g}B_i$. By construction, the sets
$X_g$ form a partition of $\mathcal J$ satisfying
\eqref{eq:part-count}. Summing \eqref{eq:prefix-balance}
and $\bar c(B_i\cap\mathcal J_{\mathrm S})\le R_g$ over
the $m_g$ machines with configuration $g$ yields
\eqref{eq:part-prefix} and \eqref{eq:part-small},
respectively.
\end{proof}

\subsection{Assigning jobs to groups by dynamic programming}
\label{subsec:group-dp}

Fix a nonnegative integer vector $(m_g)_{g\in\mathcal G}$
satisfying \eqref{eq:freq}. We use dynamic programming to find
a partition $(X_g)_{g\in\mathcal G^+}$ of $\mathcal J$ satisfying
\eqref{eq:part-count}--\eqref{eq:part-small}, if one exists.
At stage $j$ ($1\le j\le n$), the dynamic program assigns
job $j$ to a group. Since $\mathcal J_\ell=\{1,\ldots,N_\ell\}$,
the jobs assigned by the end of stage $N_\ell$ are precisely
those in $\mathcal J_\ell$. Thus, for each $\ell$, we can
check the bounds in \eqref{eq:part-prefix} at stage $N_\ell$
using only the total number of jobs assigned to each group.
The state therefore need not include separate job counts
for the $H$ processing-time classes.

For each $g\in\mathcal G^+$, let
$S_g=\{s\in\{1,\ldots,K\}\mid\alpha_s^g>0\}$.
By \eqref{eq:part-count}, a large job from class
$\mathcal W_s$ can be assigned to group $g$ only if
$s\in S_g$. At stage $j$ ($0\le j\le n$), we represent
an assignment of the first $j$ jobs to the groups by the
state vector
\[
 \bigl(u_g,(y_{gs})_{s\in S_g},z_g\bigr)_{g\in\mathcal G^+},
\]
where, for each $g\in\mathcal G^+$, $u_g$ denotes the
number of small jobs assigned to group $g$, $y_{gs}$
denotes the number of large jobs from class $\mathcal W_s$
assigned to group $g$ ($s\in S_g$), and $z_g$ denotes the
total rounded cost of the small jobs assigned to group $g$
in units of $\lambda$. By \eqref{eq:round-small}, $z_g$
is the sum of $\widetilde c_r$ over these small jobs.

At stage~$0$, the only state is the all-zero vector.
For $j=1,\ldots,n$, we consider each state retained at
stage $j-1$. If $j\in\mathcal J_{\mathrm S}$, we generate
one candidate state for each group $g\in\mathcal G^+$ by
replacing $(u_g,z_g)$ with $(u_g+1,z_g+\widetilde c_j)$.
If $j\in\mathcal W_s$, we generate one candidate state
for each group $g\in\mathcal G^+$ with $s\in S_g$ by
replacing $y_{gs}$ with $y_{gs}+1$. In either case, all
other components of the state vector remain unchanged.
A candidate state is retained if and only if it satisfies
\[
 u_g\le m_gk_g,\quad
 y_{gs}\le m_g\alpha_s^g\quad(s\in S_g),\quad
 \lambda z_g\le m_gR_g
\]
for every $g\in\mathcal G^+$ and, whenever $j=N_\ell$ for
some $\ell\in\{1,\ldots,H\}$, also satisfies
\begin{equation}
 m_gL_\ell\le u_g+\sum_{s\in S_g}y_{gs}\le m_gU_\ell,
 \qquad g\in\mathcal G^+.
 \label{eq:stage}
\end{equation}
If the same state is generated more than once at stage $j$,
it is retained only once. For each retained state, we record one predecessor state at stage $j-1$ and the group to which
job $j$ was assigned in the corresponding transition.

If no state is retained at some stage, the dynamic program
terminates and reports that no partition satisfying
\eqref{eq:part-count}--\eqref{eq:part-small} exists for
the given vector $(m_g)_{g\in\mathcal G}$. Otherwise, we
recover a partition $(X_g)_{g\in\mathcal G^+}$ by backtracking from any state retained at stage $n$ to stage~$0$.

\begin{lemma}
\label{lem:group-dp}
For any nonnegative integer vector $(m_g)_{g\in\mathcal G}$
satisfying \eqref{eq:freq}, the dynamic program determines
whether $\mathcal J$ admits a partition
$(X_g)_{g\in\mathcal G^+}$ satisfying
\eqref{eq:part-count}--\eqref{eq:part-small} and, if so,
constructs such a partition. The running time is
$(nQ)^{O(GQ)}$, where $G=|\mathcal G^+|$.
\end{lemma}

\begin{proof}
Consider two assignments of the first $j$ jobs that satisfy
all bounds imposed up to stage $j$ and yield the same state.
For each group, the state determines the contributions of
the first $j$ jobs to \eqref{eq:part-count} and
\eqref{eq:part-small}. It remains to consider
\eqref{eq:part-prefix}. If $N_\ell\le j$, the bounds for
$\mathcal J_\ell$ have already been satisfied and cannot
be affected by the assignment of the remaining jobs.
If $N_\ell>j$, then $\{1,\ldots,j\}\subseteq\mathcal J_\ell$,
so each group $g$ has received exactly
$u_g+\sum_{s\in S_g}y_{gs}$ jobs from $\mathcal J_\ell$
in both assignments. Hence the two partial assignments
admit the same feasible extensions, and it suffices to
record one predecessor for each retained state.

Suppose that $(X_g)_{g\in\mathcal G^+}$ is a partition of
$\mathcal J$ satisfying \eqref{eq:part-count}--\eqref{eq:part-small}.
We show by induction on $j$ that the state induced by the
assignment of the first $j$ jobs according to this partition
is retained at stage $j$. The claim holds for $j=0$.
Assume that it holds for $j-1$, and let $g$ be the group
such that $j\in X_g$. If $j\in\mathcal J_{\mathrm S}$,
the dynamic program considers every group. If
$j\in\mathcal W_s$, then by \eqref{eq:part-count},
$m_g\alpha_s^g=|X_g\cap\mathcal W_s|\ge1$, implying that
$s\in S_g$. In either case, assigning job $j$ to group $g$
generates the required state. Since the job counts and the
total rounded cost of the small jobs in each group do not
exceed their final values in the partition, the corresponding
upper bounds are satisfied. Moreover, if $j=N_\ell$, then
for each $h\in\mathcal G^+$,
\[
 u_h+\sum_{s\in S_h}y_{hs}=|X_h\cap\mathcal J_\ell|.
\] 
Thus \eqref{eq:stage} follows from \eqref{eq:part-prefix}.
Consequently, the state is retained at stage $j$, completing the induction.

Conversely, let $(X_g)_{g\in\mathcal G^+}$ be the partition
of $\mathcal J$ obtained by backtracking from any state
retained at stage $n$. The bounds imposed at stages
$N_1,\ldots,N_H$ ensure that \eqref{eq:part-prefix} holds.
Moreover, $\bar c(X_g\cap\mathcal J_{\mathrm S})
=\lambda z_g\le m_gR_g$ for each $g\in\mathcal G^+$,
which gives \eqref{eq:part-small}. To verify
\eqref{eq:part-count}, observe that
\[
 |X_g\cap\mathcal J_{\mathrm S}|\le m_gk_g,\quad
 |X_g\cap\mathcal W_s|\le m_g\alpha_s^g,
 \quad 1\le s\le K
\]
for every $g\in\mathcal G^+$. For $s\notin S_g$, both
sides of the latter inequality are zero. By \eqref{eq:freq} and the definition of $k_g$, the upper bounds on the numbers of small jobs sum to $\sum_{g\in\mathcal G^+}m_gk_g=|\mathcal J_{\mathrm S}|$. For each $s$, the corresponding upper bounds for $\mathcal W_s$ sum to  $\sum_{g\in\mathcal G^+}m_g\alpha_s^g=|\mathcal W_s|$. Since each job is assigned to exactly one group, the actual counts in each
case sum to the corresponding total. Thus every count attains its  upper bound, proving \eqref{eq:part-count}.
 
Finally, we consider the time complexity of the dynamic
program. Since $\delta=1/Q$ and $\lambda=T/(qQ^2)$, it
follows from \eqref{eq:budget} that
\[
 \frac{m_gR_g}{\lambda}
 =m_g\left(q(Q^2+2Q)-Qb_gt_g
           -q\sum_{s\in S_g}s\alpha_s^g\right).
\]
Thus, the sets $S_g$ and the integer upper bounds
$m_gR_g/\lambda$ on $z_g$ for all $g\in\mathcal G^+$
can be determined in $O(GK)=O(GQ^2)$ time. Since
$|S_g|\le\sum_{s=1}^K\alpha_s^g\le Q-1$, the vector
$\bigl(u_g,(y_{gs})_{s\in S_g}\bigr)$ has at most $Q$
components, each taking values in $\{0,\ldots,n\}$.
Moreover, $0\le\widetilde c_j\le qQ$ for every small job
$j$, so $z_g\in\{0,\ldots,nqQ\}$. Hence, the number of
states at each stage is bounded by
$D=\bigl((n+1)^Q(nqQ+1)\bigr)^G$. For $j=1,\ldots,n$,
each state retained at stage $j-1$ generates at most
$G$ candidate states at stage $j$. Since
$N_1<\cdots<N_H$, the bounds in \eqref{eq:stage} are
checked for at most one value of $\ell$ at each stage.
It takes $O(GQ)$ time to generate a candidate state
and check the bounds for all $G$ groups. Using a table
indexed by the $O(GQ)$ components of the state vector,
we can also identify duplicate states and record a
predecessor in $O(GQ)$ time per candidate state.
Thus, the time complexity of each stage, including
$O(D)$ time for table initialization, is $O(DG^2Q)$.
Since there are $n$ stages and backtracking takes $O(n)$
time, the overall time complexity of the dynamic program is
\[
 O(GQ^2+nDG^2Q+n)=O(nDG^2Q)=(nQ)^{O(GQ)},
\]
where $1\le G\le m<n$ and $q\le n$.
\end{proof}

\subsection{Assigning jobs to machines within each group}
\label{subsec:group-distribution}

For each group $g\in\mathcal G^+$, we assign the jobs in $X_g$
to the $m_g$ machines in the group by constructing two
partitions of $X_g$ into blocks of size $m_g$. The first
partition is based on job indices and is used to satisfy
\eqref{eq:prefix-balance}. The second is based on rounded
costs and is used to ensure the job counts specified by
configuration $g$ and to bound the total rounded cost of
the small jobs on each machine. We decompose the bipartite
multigraph defined by these two partitions into $m_g$
perfect matchings, one for each machine. Each perfect
matching selects exactly one job from each block of both
partitions.

\begin{lemma}
\label{lem:group-distribution}
Let $g\in\mathcal G^+$ and suppose that $X_g\subseteq\mathcal J$
satisfies \eqref{eq:part-count} and \eqref{eq:part-prefix}.
The jobs in $X_g$ can be assigned to the $m_g$ machines in
group $g$ so that each machine $M_i$ receives a set $B_i$
satisfying \eqref{eq:prefix-balance},
$|B_i\cap\mathcal J_{\mathrm S}|=k_g$, and
$|B_i\cap\mathcal W_s|=\alpha_s^g$ for $s=1,\ldots,K$.
Moreover, the total rounded cost of the small jobs assigned
to each machine $M_i$ satisfies
\begin{equation}
 \bar c(B_i\cap\mathcal J_{\mathrm S})
 \le \frac{\bar c(X_g\cap\mathcal J_{\mathrm S})}{m_g}
      +\left(1-\frac{1}{m_g}\right)\delta T.
 \label{eq:group-weight-bounds}
\end{equation}
Such an assignment can be found in $O(m_g^2b_g^2)$ time.
\end{lemma}

\begin{proof}
Let $d=m_g$, $b=b_g$, and $X=X_g$. By \eqref{eq:part-count}
and the definition of $k_g$, we have $|X|=db$. We first
arrange the jobs in $X$ in increasing order of their indices
and divide the resulting list into $b$ consecutive blocks
$I_1,\ldots,I_b$, each containing $d$ jobs. For each
$\ell=1,\ldots,H$, let $x_\ell=|X\cap\mathcal J_\ell|$.
Since $\mathcal J_\ell=\{1,\ldots,N_\ell\}$, the jobs in
$X\cap\mathcal J_\ell$ are precisely the first $x_\ell$
jobs in the list. They occupy $\lfloor x_\ell/d\rfloor$
complete blocks and, if $d$ does not divide $x_\ell$,
part of the next block. Thus, any subset $B\subseteq X$
containing exactly one job from each block $I_h$ satisfies
\[
 L_\ell\le\left\lfloor\frac{x_\ell}{d}\right\rfloor
 \le |B\cap\mathcal J_\ell|
 \le\left\lceil\frac{x_\ell}{d}\right\rceil\le U_\ell,
\]
where the first and last inequalities follow from
\eqref{eq:part-prefix} and the integrality of $L_\ell$
and $U_\ell$.

We next arrange the jobs in $X$ in nonincreasing order of
their rounded costs $\bar c_j$ and divide the resulting list
into $b$ consecutive blocks $P_1,\ldots,P_b$, each containing
$d$ jobs. Since $\bar c_j>\delta T$ for large jobs and
$\bar c_j\le\delta T$ for small jobs, all large jobs precede
all small jobs. For each $s$, the jobs in $X\cap\mathcal W_s$ occur consecutively in the list, since their rounded cost is $s\delta^2 T$ and distinct large-job classes have distinct rounded costs. By \eqref{eq:part-count},
$|X\cap\mathcal W_s|=d\alpha_s^g$ for $s=1,\ldots,K$.
Since all these cardinalities are multiples of $d$, the
jobs in $X\cap\mathcal W_s$ occupy exactly $\alpha_s^g$
complete blocks for each $s$. The remaining $k_g$ blocks
consist entirely of small jobs. Thus, any subset
$B\subseteq X$ containing exactly one job from each block
$P_h$ satisfies $|B\cap\mathcal J_{\mathrm S}|=k_g$ and
$|B\cap\mathcal W_s|=\alpha_s^g$ for $s=1,\ldots,K$.

We construct a bipartite multigraph whose left and right
vertices represent the blocks $I_1,\ldots,I_b$ and
$P_1,\ldots,P_b$, respectively. For each job $j\in X$,
we add an edge labeled $j$ joining the two vertices
corresponding to the blocks containing $j$. Jobs belonging
to the same pair of blocks correspond to parallel edges.
Since each block contains exactly $d$ jobs, the multigraph
is $d$-regular. Its edge set can therefore be decomposed
into $d$ edge-disjoint perfect matchings \citep{Konig1916}.
We assign the jobs corresponding to each perfect matching
to a distinct machine in group $g$. Since the perfect
matchings partition the edge set, each job is assigned to
exactly one machine. Moreover, each perfect matching covers
every vertex exactly once, so each machine receives exactly
one job from each block of both partitions. It follows from
the construction of the blocks $I_h$ and $P_h$ that each
machine satisfies \eqref{eq:prefix-balance} and receives
the numbers of jobs specified by configuration $g$.
Figure~\ref{fig:distribution} illustrates this construction
for $d=2$ and $b=3$.

\begin{figure}[htbp]
\centering
\begin{tikzpicture}[
  x=1cm,y=1.65cm,font=\small,
  head/.style={font=\small\bfseries},
  block/.style={circle,draw,line width=.65pt,fill=black!3,
    minimum size=8.5mm,inner sep=0pt},
  job/.style={fill=white,inner xsep=2.5pt,inner ysep=1.5pt},
  first/.style={line width=.85pt},
  second/.style={line width=.85pt,dash pattern=on 4pt off 2.3pt}]
\node[head] at (-.95,1.58) {Blocks by job index};
\node[head] at (7.35,1.58) {Blocks by rounded cost};
\foreach \h/\y/\a/\b/\c/\d in
  {1/1/1/2/1/4,2/0/3/4/3/6,3/-1/5/6/2/5}{
  \node[block] (I\h) at (0,\y) {$I_{\h}$};
  \node[block] (P\h) at (6.4,\y) {$P_{\h}$};
  \node[anchor=east] at (-.57,\y) {$\{j_{\a},j_{\b}\}$};
  \node[anchor=west] at (6.97,\y) {$\{j_{\c},j_{\d}\}$};
}
\draw[first] (I1) -- node[job] {$j_1$} (P1);
\draw[first] (I2) -- node[job,pos=.74] {$j_3$} (P2);
\draw[first] (I3) -- node[job] {$j_5$} (P3);
\draw[second] (I2) -- node[job,pos=.68] {$j_4$} (P1);
\draw[second] (I3) -- node[job,pos=.32] {$j_6$} (P2);
\draw[second,preaction={draw=white,solid,line width=4pt,
  shorten <=1pt,shorten >=1pt}]
  (I1) .. controls (4.4,.55) and (2,-.55) ..
  node[job,pos=.18] {$j_2$} (P3);
\end{tikzpicture}
\caption{Decomposition into two perfect matchings for
$m_g=2$ and $b_g=3$. One machine receives $\{j_1,j_3,j_5\}$
(solid edges) and the other $\{j_2,j_4,j_6\}$ (dashed edges).}
\label{fig:distribution}
\end{figure}
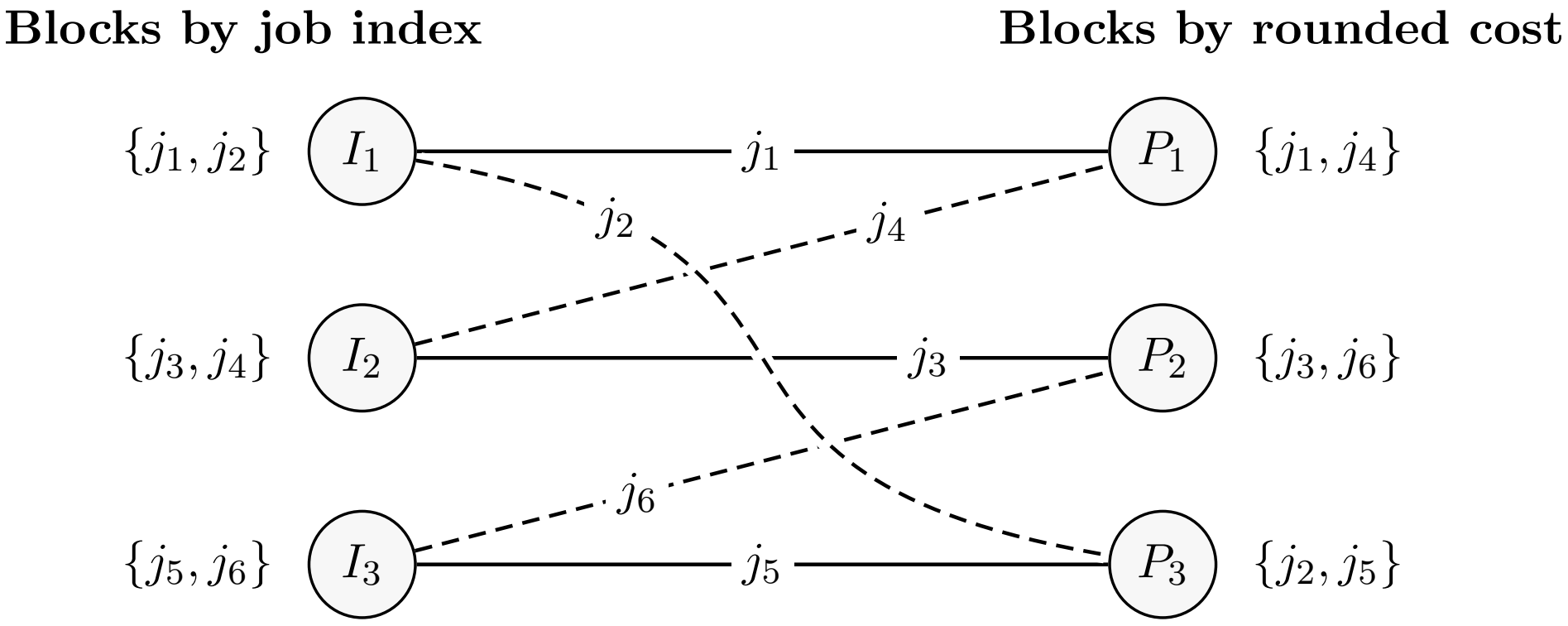

It remains to establish \eqref{eq:group-weight-bounds}.
If $k_g=0$, the inequality holds trivially. Suppose that
$k_g\ge1$ and consider any machine $M_i$ in group $g$.
The small jobs in $X$ constitute the last $k_g$ blocks
$P_{b-k_g+1},\ldots,P_b$. For each $h=b-k_g+1,\ldots,b$,
let $\eta_h^{\max}$ and $\eta_h^{\min}$ denote the largest
and smallest rounded costs of the jobs in $P_h$, respectively.
Since $M_i$ receives exactly one job from $P_h$ and the
average rounded cost of the jobs in $P_h$ is at least
$\bigl(\eta_h^{\max}+(d-1)\eta_h^{\min}\bigr)/d$, we have
\[
 \bar c(B_i\cap P_h)-\frac{\bar c(P_h)}{d}
 \le \eta_h^{\max}
     -\frac{\eta_h^{\max}+(d-1)\eta_h^{\min}}{d}
 =\left(1-\frac{1}{d}\right)
  (\eta_h^{\max}-\eta_h^{\min}).
\]
Summing over $h=b-k_g+1,\ldots,b$ yields
\[
\begin{aligned}
 \bar c(B_i\cap\mathcal J_{\mathrm S})
 -\frac{\bar c(X\cap\mathcal J_{\mathrm S})}{d}
 &\le \left(1-\frac{1}{d}\right)
      \sum_{h=b-k_g+1}^{b}
      (\eta_h^{\max}-\eta_h^{\min})\\
 &\le \left(1-\frac{1}{d}\right)
      (\eta_{b-k_g+1}^{\max}-\eta_b^{\min})\\
 &\le \left(1-\frac{1}{d}\right)\delta T.
\end{aligned}
\]
The second inequality follows from
$\eta_h^{\min}\ge\eta_{h+1}^{\max}$ for $b-k_g+1\le h<b$,
since the jobs are arranged in nonincreasing order of
their rounded costs. The last inequality follows from
$0\le\bar c_j\le\delta T$ for every small job $j$.

Since $|X|=db$, sorting the jobs in $X$ by index and by
rounded cost to form the two partitions takes
$O(db\log(db+1))$ time. The bipartite multigraph can then
be constructed in $O(db)$ time. We find the $d$ perfect
matchings successively, deleting the edges of each matching
before finding the next one. For $r=d,d-1,\ldots,1$, the
remaining $r$-regular bipartite multigraph has $2b$ vertices
and $rb$ edges. A perfect matching can be found in $O(rb^2)$
time, since at most $b$ augmentations are required and each
augmenting path can be found in $O(rb)$ time by breadth-first
search. Hence the total running time is
\[
 O\!\left(db\log(db+1)+\sum_{r=1}^{d}rb^2\right)
 =O(d^2b^2)=O(m_g^2b_g^2).
 \qedhere
\]
\end{proof}

The bound in \eqref{eq:group-weight-bounds} is tight.
Consider an instance in which one small job in $X_g$ has
rounded cost $\delta T$ and all other small jobs have zero
cost. For the machine receiving this job, the total rounded
cost of its small jobs exceeds the group average by exactly
$(1-1/m_g)\delta T$.

\subsection{The approximation scheme and its analysis}
\label{subsec:general-analysis}

For $n>m\ge2$, we apply Algorithm~\ref{alg:search} with
$\theta=3$ and the relaxed decision procedure $\mathbf B$
given in Algorithm~\ref{alg:general}. For each vector satisfying
\eqref{eq:freq}, the dynamic program of Section~\ref{subsec:group-dp}
determines whether $\mathcal J$ admits a partition satisfying
\eqref{eq:part-count}--\eqref{eq:part-small}. Once such a
partition is found, we assign the jobs in each group to
individual machines as in Section~\ref{subsec:group-distribution}.

\begin{algorithm}[!htbp]
\small\linespread{1.03}\selectfont
\caption{Relaxed decision procedure $\mathbf B(T)$ for
arbitrary processing times}
\label{alg:general}
\begin{algorithmic}[1]
\Require An instance with $n>m\ge2$, a target value $T>0$, and $L$,   $Q$, and $\delta$ as in  Algorithm~\ref{alg:search} with   $\theta=3$.
\Ensure A schedule $\sigma\in\mathcal S^*$ with
$Z(\sigma)\le(1+3\delta)T$ or failure (implying $Z^*>T$).
\If{$T<L$}
  \State \Return failure.
\EndIf
\State Round the costs and form the classes $\mathcal M_t$
and $\mathcal W_s$ as in Section~\ref{subsec:additive-parameters}.
\State Construct the set $\mathcal G$ of configurations as in
Section~\ref{subsec:additive-descriptors}.
\For{each nonnegative integer vector $(m_g)_{g\in\mathcal G}$
satisfying \eqref{eq:freq}}
  \State Set $\mathcal G^+\gets\{g\in\mathcal G\mid m_g>0\}$
  and $S_g\gets\{s\mid\alpha_s^g>0\}$ for each $g\in\mathcal G^+$.
  \State Initialize stage~$0$ with the all-zero state.
  \For{$j=1,\ldots,n$}
    \State Start with an empty set of candidate states.
    \For{each state retained at stage $j-1$ and each
    $g\in\mathcal G^+$}
      \If{$j\in\mathcal J_{\mathrm S}$, $u_g<m_gk_g$, and
      $\lambda(z_g+\widetilde c_j)\le m_gR_g$}
        \State Form a candidate by replacing $(u_g,z_g)$ with
        $(u_g+1,z_g+\widetilde c_j)$.
      \ElsIf{$j\in\mathcal W_s$ for some $s\in S_g$ with
      $y_{gs}<m_g\alpha_s^g$}
        \State Form a candidate by increasing $y_{gs}$ by one.
      \EndIf
    \EndFor
    \If{$j=N_\ell$ for some $\ell\in\{1,\ldots,H\}$}
      \State Discard any candidate that violates \eqref{eq:stage}
      for some $g\in\mathcal G^+$.
    \EndIf
    \If{no candidate remains}
      \State Proceed to the next vector $(m_g)_{g\in\mathcal G}$
      in the outer loop.
    \EndIf
    \State Retain each distinct candidate at stage $j$.
    \State For each retained state, record one predecessor and
    the group chosen for job $j$.
  \EndFor
  \State Recover $(X_g)_{g\in\mathcal G^+}$ by backtracking
  from any state retained at stage $n$.
  \For{each $g\in\mathcal G^+$}
    \State Select $m_g$ unused machines from $\mathcal M_{t_g}$
    to form group $g$.
    \State Form the blocks $I_h$ and $P_h$ of size $m_g$ as in
    Section~\ref{subsec:group-distribution}.
    \State For each $j\in X_g$, join the two blocks containing $j$
    by an edge labeled $j$.
    \State Decompose the resulting bipartite multigraph into
    $m_g$ perfect matchings.
    \State Assign the jobs represented by each matching to a distinct
    machine in group $g$.
  \EndFor
  \State Schedule the jobs on each machine according to the SPT rule.
  \State \Return $\sigma=(B_1,\ldots,B_m)$.
\EndFor
\State \Return failure.
\end{algorithmic}
\end{algorithm}

\begin{theorem}
\label{thm:additive-ptas}
For arbitrary processing times and additive assignment costs,
$\operatorname{LEX}(\sum C_j,\operatorname{MMC})$ admits a PTAS.
For any fixed $0<\epsilon\le1$, the running time is
$O(m\log(m+1)+n^{d_\epsilon})$, where
$d_\epsilon=(1/\epsilon)^{O(1/\epsilon)}$.
\end{theorem}

\begin{proof}
For $m=1$ or $n\le m$, an optimal schedule can be obtained
as described in Section~\ref{sec:preparation}. Assume that
$n>m\ge2$ and fix $T>0$. To verify \textup{(P1)}, suppose
that $Z^*\le T$. Then $T\ge L$ and, by
Lemma~\ref{lem:completeness}, there exists a vector
$(m_g)_{g\in\mathcal G}$ satisfying \eqref{eq:freq} for
which $\mathcal J$ admits a partition satisfying
\eqref{eq:part-count}--\eqref{eq:part-small}. Since
$\mathbf B(T)$ examines the vectors satisfying \eqref{eq:freq}
in turn, Lemma~\ref{lem:group-dp} guarantees that it finds
such a partition. By Lemma~\ref{lem:group-distribution},
the jobs in each group can then be assigned to individual
machines. Hence $\mathbf B(T)$ returns a schedule.

To verify \textup{(P2)}, suppose that $\mathbf B(T)$ returns
a schedule $\sigma=(B_1,\ldots,B_m)$. By
Lemma~\ref{lem:group-distribution}, $\sigma$ satisfies
\eqref{eq:prefix-balance} and hence belongs to $\mathcal S^*$
by Theorem~\ref{thm:characterization}. Consider any machine
$M_i$ in group $g\in\mathcal G^+$. By \eqref{eq:part-small},
the average rounded cost of the small jobs per machine in
group $g$ is at most $R_g$. It follows from
\eqref{eq:group-weight-bounds} that
\[
 \bar c(B_i\cap\mathcal J_{\mathrm S})
 \le \frac{\bar c(X_g\cap\mathcal J_{\mathrm S})}{m_g}
      +\left(1-\frac{1}{m_g}\right)\delta T
 \le R_g+\left(1-\frac{1}{m_g}\right)\delta T.
\]
By construction, $M_i\in\mathcal M_{t_g}$, $|B_i|=b_g$, and
$|B_i\cap\mathcal W_s|=\alpha_s^g$ for $s=1,\ldots,K$. Since all
costs are rounded up, \eqref{eq:budget} gives
\[
\begin{aligned}
 Z_i(\sigma)
 &=b_ga_i+c(B_i)\\
 &\le b_g\bar a_i+\bar c(B_i\cap\mathcal J_{\mathrm L})
      +\bar c(B_i\cap\mathcal J_{\mathrm S})\\
 &=(1+2\delta)T-R_g+\bar c(B_i\cap\mathcal J_{\mathrm S})\\
 &\le (1+2\delta)T+\left(1-\frac{1}{m_g}\right)\delta T\\
 &\le (1+3\delta)T.
\end{aligned}
\]
Taking the maximum over all machines gives
$Z(\sigma)\le(1+3\delta)T$, establishing \textup{(P2)}
with $\theta=3$. By Lemma~\ref{lem:threshold-search},
Algorithm~\ref{alg:search} therefore returns a schedule
$\hat\sigma\in\mathcal S^*$ satisfying
$Z(\hat\sigma)\le(1+\epsilon)Z^*$.

The preprocessing and the solution of the special cases take
$O(m\log(m+1)+n\log(n+1))$ time. For $n>m\ge2$, consider
a single call to $\mathbf B$. Rounding the costs and
constructing $\mathcal G$ take $O(n)+Q^{O(Q)}$ time.
Since $0\le m_g\le m$ for each $g\in\mathcal G$, at most
$(m+1)^{|\mathcal G|}$ vectors need to be examined, each
of which can be checked against \eqref{eq:freq} in
$Q^{O(Q)}$ time. For each vector satisfying \eqref{eq:freq},
the dynamic program runs in $(nQ)^{O(GQ)}$ time by
Lemma~\ref{lem:group-dp}, where $G\le|\mathcal G|$.
Once a partition is found, assigning the jobs to individual
machines takes
$O(\sum_{g\in\mathcal G^+}m_g^2b_g^2)=O(n^2)$ time by
Lemma~\ref{lem:group-distribution} and \eqref{eq:freq}.
Since $m+1\le n$ and $|\mathcal G|=Q^{O(Q)}$, each call
to $\mathbf B$ takes $(nQ)^{Q^{O(Q)}}$ time. By
Lemma~\ref{lem:threshold-search}, the binary search makes
$O(\log(qQ))$ such calls. Thus, with $Q=\lceil8/\epsilon\rceil$,
the overall running time is
$O(m\log(m+1)+n^{d_\epsilon})$, where
$d_\epsilon=(1/\epsilon)^{O(1/\epsilon)}$.
\end{proof}

\section{An EPTAS for a fixed number of distinct processing times}
\label{sec:eptas}
In this section, we develop an EPTAS for
$\operatorname{LEX}(\sum C_j,\operatorname{MMC})$ when the
number $H$ of distinct processing times is fixed. We refine
the machine configurations of
Section~\ref{subsec:additive-descriptors} by specifying the
number of jobs of each processing time assigned to a machine.
We use a mixed-integer linear program (MILP) to determine
the number of machines of each configuration and a fractional
assignment of the small jobs. We then round this assignment
by bipartite matching within each processing-time class
to preserve the prescribed job counts on each machine.

\subsection{Machine configurations and a mixed-integer linear program}
\label{subsec:eptas-milp}
Fix a target value $T\ge L$ and round the assignment costs
as in Section~\ref{subsec:additive-parameters}. In this section, a machine configuration is a triple
$g=(t_g,\boldsymbol d^g,\boldsymbol A^g)$. A machine with
configuration $g$ belongs to $\mathcal M_{t_g}$, where
$t_g\in\{0,\ldots,2Q\}$. The vector $\boldsymbol
d^g=(d_1^g,\ldots,d_H^g)$ specifies the number $d_\ell^g$ of jobs from each class $\mathcal E_\ell$ assigned to the machine. The $H\times K$ matrix $\boldsymbol A^g=(\alpha_{\ell s}^g)$ specifies the number $\alpha_{\ell s}^g$ of these jobs that belong to $\mathcal W_s$. All entries of $\boldsymbol d^g$ and $\boldsymbol A^g$ are nonnegative integers. The number of small jobs from $\mathcal E_\ell$ assigned to the machine is therefore $k_\ell^g=d_\ell^g-\sum_{s=1}^K\alpha_{\ell s}^g$.

For a machine with configuration $g$, the number of jobs
with processing time at least $v_\ell$ is
$\sum_{r=1}^{\ell}d_r^g$, since
$\mathcal J_\ell=\bigcup_{r=1}^{\ell}\mathcal E_r$.
Thus, by \eqref{eq:prefix-balance}, we require
\begin{equation}
 L_\ell\le\sum_{r=1}^{\ell}d_r^g\le U_\ell,
 \quad 1\le\ell\le H.
 \label{eq:eptas-class-counts}
\end{equation}
The entries of $\boldsymbol A^g$ must satisfy
\[
\begin{alignedat}{2}
 \alpha_{\ell s}^g
 &\le|\mathcal E_\ell\cap\mathcal W_s|,
 \quad  1\le\ell\le H,\ 1\le s\le K,\\
 \sum_{s=1}^K\alpha_{\ell s}^g 
 & \le d_\ell^g, \quad   1\le\ell\le H,\\
 \sum_{\ell=1}^H\sum_{s=1}^K\alpha_{\ell s}^g
 &\le Q-1, 
\end{alignedat}
\]
where the last inequality is necessary because the
job-dependent costs of any $Q$ large jobs sum to more
than $T$. In the notation of
Section~\ref{subsec:additive-descriptors}, the total number
of jobs assigned to the machine and the number of large
jobs from each class $\mathcal W_s$ are given by
\[
 b_g=\sum_{\ell=1}^H d_\ell^g,\quad
 \alpha_s^g=\sum_{\ell=1}^H\alpha_{\ell s}^g
 \quad (1\le s\le K)
\]
respectively. In particular, $b_g\in\{L_H,U_H\}$ by
\eqref{eq:eptas-class-counts} with $\ell=H$. With these
values of $b_g$ and $\alpha_s^g$, we define $R_g$ as in
\eqref{eq:budget}. Let $\mathcal G_H$ denote the set of
all such configurations with $R_g\ge0$. Since
$U_\ell-L_\ell\le1$, the $\ell$th partial sum in
\eqref{eq:eptas-class-counts} is either $L_\ell$ or
$U_\ell$. We enumerate all nondecreasing sequences of
these partial sums. For each such sequence, the first
term gives $d_1^g$, and the differences between consecutive
terms give $d_2^g,\ldots,d_H^g$. Thus there are at most
$2^H$ choices for $\boldsymbol d^g$. Since there are
$2Q+1$ choices for $t_g$ and the $HK=HQ^2$ entries of
$\boldsymbol A^g$ are nonnegative integers with sum at
most $Q-1$, we have
\[
 |\mathcal G_H|
 \le (2Q+1)2^H\binom{HQ^2+Q-1}{Q-1}
 =2^H(HQ)^{O(Q)}.
\]

For each $\ell=1,\ldots,H$, let
$\mathcal E_\ell^{\mathrm S}=\mathcal E_\ell\cap\mathcal J_{\mathrm S}$
denote the set of small jobs with processing time $v_\ell$.
For each $g\in\mathcal G_H$, let $m_g$ be a nonnegative
integer variable denoting the number of machines with
configuration $g$. These machines form group~$g$.
For each $g\in\mathcal G_H$ and $j\in\mathcal J_{\mathrm S}$,
let $z_{gj}$ be a nonnegative continuous variable denoting
the fraction of job $j$ assigned to group~$g$.
We seek a feasible solution to the following MILP.
\begin{alignat}{2}
 \sum_{g\in\mathcal G_H:\,t_g=t}m_g
 &=|\mathcal M_t|, &&\quad 0\le t\le2Q,
 \label{eq:milp-levels}\\
 \sum_{g\in\mathcal G_H}m_g\alpha_{\ell s}^g
 &=|\mathcal E_\ell\cap\mathcal W_s|,
 &&\quad 1\le\ell\le H,\ 1\le s\le K,
 \label{eq:milp-large}\\
 \sum_{g\in\mathcal G_H}z_{gj}
 &=1, &&\quad j\in\mathcal J_{\mathrm S},
 \label{eq:milp-cover}\\
 \sum_{j\in\mathcal E_\ell^{\mathrm S}}z_{gj}
 &=m_gk_\ell^g, &&\quad g\in\mathcal G_H,\ 1\le\ell\le H,
 \label{eq:milp-small-count}\\
 \sum_{j\in\mathcal J_{\mathrm S}}\bar c_jz_{gj}
 &\le m_gR_g, &&\quad g\in\mathcal G_H.
 \label{eq:milp-small-weight}
\end{alignat}

Equation~\eqref{eq:milp-levels} ensures that the machines
in each class $\mathcal M_t$ can be partitioned into groups
of the prescribed sizes. By \eqref{eq:milp-large}, the
number of large jobs required by the configurations for
each pair $(\ell,s)$ equals the number of jobs in
$\mathcal E_\ell\cap\mathcal W_s$.
Equation~\eqref{eq:milp-cover} requires the fractions of each small job assigned to the groups to sum to one. For each $g$ and $\ell$, the fractions of jobs from $\mathcal E_\ell^{\mathrm S}$ assigned to group~$g$ must sum to $m_gk_\ell^g$ by \eqref{eq:milp-small-count}.
Inequality~\eqref{eq:milp-small-weight} bounds the total rounded cost of the small jobs assigned to group~$g$ over all $H$ classes by $m_gR_g$.
By the definition of $k_\ell^g$ and
\eqref{eq:milp-large}--\eqref{eq:milp-small-count}, we have,
for each $\ell=1,\ldots,H$,
\[
\begin{aligned}
 \sum_{g\in\mathcal G_H}m_gd_\ell^g
 &=\sum_{g\in\mathcal G_H}m_gk_\ell^g
   +\sum_{s=1}^K\sum_{g\in\mathcal G_H}m_g\alpha_{\ell s}^g\\
 &=|\mathcal E_\ell^{\mathrm S}|
   +\sum_{s=1}^K|\mathcal E_\ell\cap\mathcal W_s|
 =|\mathcal E_\ell|.
\end{aligned}
\]
Summing over $\ell$ gives
$\sum_{g\in\mathcal G_H}m_gb_g=n$,
so this equality need not be imposed separately.

\begin{lemma}
\label{lem:milp-feasible}
If $Z^*\le T$, then the MILP
\eqref{eq:milp-levels}--\eqref{eq:milp-small-weight}
is feasible.
\end{lemma}

\begin{proof}
Let $\sigma=(B_1,\ldots,B_m)\in\mathcal S^*$ be a schedule
with $Z(\sigma)\le T$. For each machine $M_i$, we refine
the configuration used in the proof of
Lemma~\ref{lem:completeness} by specifying the job counts
for each processing-time class. Define $g(i)$ by
\[
 t_{g(i)}=t_i,\quad
 d_\ell^{g(i)}=|B_i\cap\mathcal E_\ell|,\quad
 \alpha_{\ell s}^{g(i)}
 =|B_i\cap\mathcal E_\ell\cap\mathcal W_s|.
\]
Since $\sum_{r=1}^{\ell}d_r^{g(i)}
=|B_i\cap\mathcal J_\ell|$, the bounds in
\eqref{eq:eptas-class-counts} follow from
\eqref{eq:prefix-balance}. The first two inequalities
for $\boldsymbol A^{g(i)}$ hold by construction.
The third holds because $Z_i(\sigma)\le T$ implies that
$M_i$ receives at most $Q-1$ large jobs. Summing over
$\ell$ gives $b_{g(i)}=|B_i|$ and
$\alpha_s^{g(i)}=|B_i\cap\mathcal W_s|$ for $s=1,\ldots,K$.
As in the proof of Lemma~\ref{lem:completeness},
Lemma~\ref{lem:round} and \eqref{eq:budget} give
\[
 0\le\bar c(B_i\cap\mathcal J_{\mathrm S})
 \le (1+2\delta)T-|B_i|\bar a_i
     -\bar c(B_i\cap\mathcal J_{\mathrm L})
 =R_{g(i)}.
\]
Hence $g(i)\in\mathcal G_H$.

For each $g\in\mathcal G_H$, let $m_g$ be the number of machines $M_i$ with $g(i)=g$. For each such $g$ and each small job $j$, set $z_{gj}=1$ if $\sigma$ assigns $j$ to a machine with configuration $g$ and $z_{gj}=0$ otherwise.
Then \eqref{eq:milp-levels}--\eqref{eq:milp-cover} hold
by construction. For each machine $M_i$ with $g(i)=g$,
we have
$|B_i\cap\mathcal E_\ell^{\mathrm S}|
=d_\ell^g-\sum_{s=1}^K\alpha_{\ell s}^g=k_\ell^g$
for $\ell=1,\ldots,H$. Summing the small job counts and
the corresponding rounded costs over all machines with
configuration $g$, we obtain
\[
\begin{aligned}
 \sum_{j\in\mathcal E_\ell^{\mathrm S}}z_{gj}
 &=\sum_{i:\,g(i)=g}|B_i\cap\mathcal E_\ell^{\mathrm S}|
 =m_gk_\ell^g,\quad 1\le\ell\le H,\\
 \sum_{j\in\mathcal J_{\mathrm S}}\bar c_jz_{gj}
 &=\sum_{i:\,g(i)=g}\bar c(B_i\cap\mathcal J_{\mathrm S})
 \le m_gR_g.
\end{aligned}
\]
Thus \eqref{eq:milp-small-count} and
\eqref{eq:milp-small-weight} also hold.
\end{proof}

\subsection{Rounding the fractional assignment of small jobs}
\label{subsec:eptas-rounding}

Let $(m_g,z_{gj})$ be a feasible solution to the MILP
\eqref{eq:milp-levels}--\eqref{eq:milp-small-weight}.
By \eqref{eq:milp-levels}, we can partition $\mathcal M$
into groups such that, for each $g\in\mathcal G_H$ with
$m_g>0$, group~$g$ consists of $m_g$ machines from
$\mathcal M_{t_g}$. For each pair $(\ell,s)$, all jobs
in $\mathcal E_\ell\cap\mathcal W_s$ have processing time
$v_\ell$ and rounded cost $s\delta^2 T$. We may therefore
distribute these jobs arbitrarily among the machines,
provided that each machine in group~$g$ receives exactly
$\alpha_{\ell s}^g$ such jobs. Equation~\eqref{eq:milp-large} ensures that such a distribution exists.

For each $g\in\mathcal G_H$ with $m_g>0$, we distribute
the fraction $z_{gj}$ of each small job $j$ equally among
the $m_g$ machines in group~$g$. Thus, the fraction of
job $j$ assigned to each machine $M_i$ in this group is
$x_{ij}=z_{gj}/m_g$. If $m_g=0$, then
\eqref{eq:milp-small-count} and the nonnegativity of
$z_{gj}$ imply that $z_{gj}=0$ for every small job $j$.
Hence, by \eqref{eq:milp-cover}, we have
$\sum_{i=1}^m x_{ij}=1$ for each $j\in\mathcal J_{\mathrm S}$.
For each machine $M_i$ in group~$g$, dividing
\eqref{eq:milp-small-count} and \eqref{eq:milp-small-weight}
by $m_g$ yields
\begin{equation}
 \sum_{j\in\mathcal E_\ell^{\mathrm S}}x_{ij}=k_\ell^g
 \quad(1\le\ell\le H),\quad
 \sum_{j\in\mathcal J_{\mathrm S}}\bar c_jx_{ij}\le R_g.
 \label{eq:slot-sums}
\end{equation}
Since each machine in group~$g$ has already been assigned
$d_\ell^g-k_\ell^g$ large jobs from $\mathcal E_\ell$,
it must receive exactly $k_\ell^g$ small jobs from this
class to attain the prescribed total of $d_\ell^g$ jobs.
We therefore apply the bipartite matching construction
of \citet{ShmoysTardos1993} separately to each nonempty
set $\mathcal E_\ell^{\mathrm S}$.

\begin{lemma}
\label{lem:class-preserving-rounding}
The fractional assignment $(x_{ij})$ of the small jobs
can be rounded to an integral assignment in which each
machine in group~$g$ receives exactly $k_\ell^g$ jobs
from $\mathcal E_\ell^{\mathrm S}$ for $\ell=1,\ldots,H$.
Moreover, the total rounded cost of the small jobs assigned
to each machine $M_i$ satisfies
\begin{equation}
 \bar c(B_i\cap\mathcal J_{\mathrm S})
 \le \sum_{j\in\mathcal J_{\mathrm S}}\bar c_jx_{ij}
      +H\delta T.
 \label{eq:eptas-small-cost}
\end{equation}
Such an assignment can be found in $O(mn^2)$ time.
\end{lemma}

\begin{proof}
For $\ell=1,\ldots,H$, let $n_\ell=|\mathcal E_\ell^{\mathrm S}|$.
If $n_\ell=0$, then $k_\ell^g=0$ for every group~$g$
with $m_g>0$ by \eqref{eq:slot-sums}. Fix $\ell$ with
$n_\ell>0$ and list the jobs in $\mathcal E_\ell^{\mathrm S}$
in nonincreasing order of their rounded costs $\bar c_j$.
For each machine $M_i$ in group~$g$, create $k_\ell^g$
slots of unit capacity. Fill the slots consecutively with
the fractions $x_{ij}>0$ in the order in which the jobs
appear in the list. If a fraction exceeds the remaining
capacity of the current slot, fill that slot and place
the remainder of the fraction in the next slot
(see Figure~\ref{fig:rounding}). Since
$\sum_{j\in\mathcal E_\ell^{\mathrm S}}x_{ij}=k_\ell^g$
by \eqref{eq:slot-sums}, all $k_\ell^g$ slots are filled
to capacity.

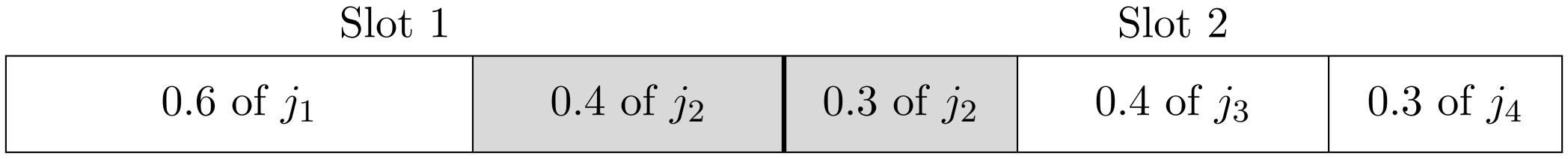
\begin{figure}[htbp]
\centering
\begin{tikzpicture}[x=0.43\linewidth,y=1cm,font=\small]
  \fill[black!15] (0.6,0) rectangle (1.3,0.85);
  \draw (0,0) rectangle (2,0.85);
  \foreach \x in {0.6,1.3,1.7}
    \draw (\x,0) -- (\x,0.85);
  \draw[very thick] (1,0) -- (1,0.85);
  \node at (0.5,1.15) {Slot 1};
  \node at (1.5,1.15) {Slot 2};
  \foreach \x/\j/\a in {0.30/1/0.6,0.80/2/0.4,1.15/2/0.3,
                         1.50/3/0.4,1.85/4/0.3}
    \node at (\x,0.425) {$\a$ of $j_{\j}$};
\end{tikzpicture}
\caption{Two consecutive slots on $M_i$ for small jobs
of the same processing time, with
$\bar c_{j_1}\ge\bar c_{j_2}\ge\bar c_{j_3}\ge\bar c_{j_4}$.
The shaded portions represent the fraction $x_{i j_2}=0.7$
of job $j_2$. The largest rounded cost in slot~2 is
$\bar c_{j_2}$, which is at most the fractional cost
$0.6\bar c_{j_1}+0.4\bar c_{j_2}$ of slot~1.}
\label{fig:rounding}
\end{figure}

Following \citet{ShmoysTardos1993}, we construct a bipartite
graph with a job node $w_j$ for each job
$j\in\mathcal E_\ell^{\mathrm S}$ on one side and a machine
node $v_{ih}$ for each slot~$h$ of class $\ell$ on machine
$M_i$ on the other. An edge $(v_{ih},w_j)$ is included if
and only if slot~$h$ on $M_i$ contains a positive fraction
of job~$j$. Since $\sum_{i=1}^m x_{ij}=1$ for each
$j\in\mathcal E_\ell^{\mathrm S}$ and each slot is filled
to capacity, the graph has $n_\ell$ job nodes and $n_\ell$
machine nodes. For any subset $A$ of job nodes, let $N(A)$
denote the set of machine nodes adjacent to at least one
node in $A$. The fractions of the jobs corresponding to
the nodes in $A$ sum to $|A|$ and occupy only the slots
corresponding to the nodes in $N(A)$. Since each slot has
unit capacity, $|A|\le|N(A)|$. By Hall's theorem, the graph
has a perfect matching. For each edge $(v_{ih},w_j)$ in
the matching, assign job~$j$ to machine $M_i$. Since every
machine node is matched, each machine in group~$g$ receives
exactly $k_\ell^g$ jobs from $\mathcal E_\ell^{\mathrm S}$.

To prove \eqref{eq:eptas-small-cost}, fix a machine $M_i$
in group~$g$ and let $k=k_\ell^g$. If $k=0$, both the
fractional and integral costs for this class are zero.
Suppose that $k\ge1$. For $h=1,\ldots,k$, let $j(h)$ denote the job matched to slot~$h$ on $M_i$. Let $\mu_h$ denote the fractional cost of slot~$h$, obtained
by multiplying the rounded cost of each job by its fraction
in that slot and summing over all jobs in the slot. Summing
over the $k$ slots gives
$\sum_{h=1}^k\mu_h
=\sum_{j\in\mathcal E_\ell^{\mathrm S}}\bar c_jx_{ij}$.
For $h=2,\ldots,k$, job $j(h)$ has a positive fraction in slot~$h$.
Since the slots were filled in nonincreasing order of rounded cost,
every job with a positive fraction in slot~$h-1$ has rounded cost
at least $\bar c_{j(h)}$. The fractions in slot~$h-1$ sum to one,
so $\bar c_{j(h)}\le\mu_{h-1}$. For the first slot,
\eqref{eq:round-small} gives $\bar c_{j(1)}\le\delta T$. It follows that
\[
\begin{aligned}
 \bar c(B_i\cap\mathcal E_\ell^{\mathrm S})
 -\sum_{j\in\mathcal E_\ell^{\mathrm S}}\bar c_jx_{ij}
 &=\sum_{h=1}^k\bar c_{j(h)}-\sum_{h=1}^k\mu_h\\
 &=\bar c_{j(1)}-\mu_k
       +\sum_{h=2}^k\bigl(\bar c_{j(h)}-\mu_{h-1}\bigr)\\
 &\le\bar c_{j(1)}-\mu_k\\
 &\le\delta T.
\end{aligned}
\]
For each class with $k_\ell^g>0$, the total rounded cost of the small jobs on $M_i$ is at most their fractional cost plus $\delta T$. Only the first slot contributes the additive term. Summing over at most $H$ classes gives \eqref{eq:eptas-small-cost}.

Computing the fractions $x_{ij}$ takes $O(mn)$ time.
For each $\ell$ with $n_\ell>0$, sorting the jobs in
$\mathcal E_\ell^{\mathrm S}$ by nonincreasing rounded
cost takes $O(n_\ell\log(n_\ell+1))$ time. Since
$x_{ij}\le1$, each positive fraction $x_{ij}$ occupies
at most two consecutive slots on $M_i$. Thus, the
bipartite graph has $2n_\ell$ vertices and at most
$2mn_\ell$ edges. We construct the graph in $O(mn_\ell)$
time by scanning the sorted list of jobs once for each
machine. Each search for an augmenting path takes
$O(mn_\ell)$ time, and $n_\ell$ augmentations suffice
to find a perfect matching. Hence the running time for
class $\ell$ is $O(mn_\ell^2)$. Since
$\sum_{\ell=1}^H n_\ell^2
\le(\sum_{\ell=1}^H n_\ell)^2\le n^2$,
the total running time is
\[
 O\!\left(mn+m\sum_{\ell=1}^H n_\ell^2\right)
 =O(mn^2).
 \qedhere
\]
\end{proof}

\subsection{The approximation scheme and its analysis}
\label{subsec:eptas-analysis}

For $n>m\ge2$, we apply Algorithm~\ref{alg:search} with
$\theta=H+2$ and the relaxed decision procedure $\mathbf B_H$
given in Algorithm~\ref{alg:eptas}. Accordingly, we set
$Q=\lceil 2(H+3)/\epsilon\rceil$ and $\delta=1/Q$.

\begin{algorithm}[!htbp]
\small\linespread{1.03}\selectfont
\caption{Relaxed decision procedure $\mathbf B_H(T)$ for fixed $H$}
\label{alg:eptas}
\begin{algorithmic}[1]
\Require An instance with $n>m\ge2$, a target value $T>0$, and $L$,   $Q$, and $\delta$ as in  Algorithm~\ref{alg:search} with   $\theta=H+2$.
\Ensure A schedule $\sigma\in\mathcal S^*$ with
$Z(\sigma)\le(1+(H+2)\delta)T$ or failure (implying $Z^*>T$).
\If{$T<L$}
  \State \Return failure.
\EndIf
\State Round the costs and form the classes $\mathcal M_t$
and $\mathcal W_s$ as in Section~\ref{subsec:additive-parameters}.
\State Construct the set $\mathcal G_H$ of configurations
and formulate the MILP
\eqref{eq:milp-levels}--\eqref{eq:milp-small-weight}.
\State Divide \eqref{eq:milp-small-weight} by $\lambda$ and
solve the resulting MILP using the algorithm of
\citet{Lenstra1983} as improved by \citet{Kannan1987}.
\If{the MILP is infeasible}
  \State \Return failure.
\EndIf
\State Let $(m_g,z_{gj})$ be the feasible solution obtained.
\For{each $g\in\mathcal G_H$ with $m_g>0$}
  \State Select $m_g$ unassigned machines from
  $\mathcal M_{t_g}$ to form group~$g$.
  \For{each machine $M_i$ in group~$g$}
    \State For each $(\ell,s)$, assign $\alpha_{\ell s}^g$
    unassigned jobs from $\mathcal E_\ell\cap\mathcal W_s$
    to $M_i$.
    \State Set $x_{ij}\gets z_{gj}/m_g$ for each
    $j\in\mathcal J_{\mathrm S}$.
    \State Create $k_\ell^g$ slots of unit capacity on
    $M_i$ for each $\ell=1,\ldots,H$.
  \EndFor
\EndFor
\For{each $\ell$ with $\mathcal E_\ell^{\mathrm S}\ne\varnothing$}
  \State Sort the jobs in $\mathcal E_\ell^{\mathrm S}$
  in nonincreasing order of their rounded costs.
  \State On each $M_i$, fill the slots for class $\ell$
  consecutively with the positive fractions $x_{ij}$
  in this order.
  \State Following \citet{ShmoysTardos1993}, construct a
  bipartite graph with a job node $w_j$ for each
  $j\in\mathcal E_\ell^{\mathrm S}$ and a machine node
  $v_{ih}$ for each slot~$h$ of class $\ell$ on $M_i$.
  \State Include an edge $(v_{ih},w_j)$ if and only if
  slot~$h$ on $M_i$ contains a positive fraction of job~$j$.
  \State Find a perfect matching in the resulting
  bipartite graph.
  \State For each edge $(v_{ih},w_j)$ in the matching,
  assign job~$j$ to $M_i$.
\EndFor
\State Schedule the jobs on each machine according to
the SPT rule.
\State \Return $\sigma=(B_1,\ldots,B_m)$.
\end{algorithmic}
\end{algorithm}

\begin{theorem}
\label{thm:eptas}
For any fixed number $H$ of distinct processing times,
$\operatorname{LEX}(\sum C_j,\operatorname{MMC})$ with additive
assignment costs admits an EPTAS whose running time is bounded
by $f(H,1/\epsilon)$ times a fixed polynomial in the input
size, where $f$ is a computable function.
\end{theorem}

\begin{proof}
For $m=1$ or $n\le m$, we obtain an optimal schedule as
described in Section~\ref{sec:preparation}. Assume that
$n>m\ge2$ and fix $T>0$. To verify \textup{(P1)}, suppose
that $Z^*\le T$. Then $T\ge L$, and the MILP
\eqref{eq:milp-levels}--\eqref{eq:milp-small-weight} is
feasible by Lemma~\ref{lem:milp-feasible}. For any feasible
solution, \eqref{eq:milp-levels} ensures that each machine
class can be partitioned into groups of the prescribed
sizes, and \eqref{eq:milp-large} ensures that all large
jobs can be assigned according to the machine configurations.
By Lemma~\ref{lem:class-preserving-rounding}, the fractional
assignment of the small jobs can be rounded to an integral
assignment. Hence $\mathbf B_H(T)$ returns a schedule.

To verify \textup{(P2)}, suppose that $\mathbf B_H(T)$ returns
a schedule $\sigma=(B_1,\ldots,B_m)$. Consider any machine
$M_i$ in group~$g$. By construction, $M_i$ receives exactly
$\alpha_{\ell s}^g$ jobs from $\mathcal E_\ell\cap\mathcal W_s$
for each pair $(\ell,s)$. By
Lemma~\ref{lem:class-preserving-rounding}, it also receives
exactly $k_\ell^g$ jobs from $\mathcal E_\ell^{\mathrm S}$
for each $\ell$. Thus
$|B_i\cap\mathcal E_\ell|=\sum_{s=1}^K\alpha_{\ell s}^g
+k_\ell^g=d_\ell^g$ for $\ell=1,\ldots,H$. It follows that
$|B_i|=b_g$ and, by \eqref{eq:eptas-class-counts},
\[
 L_\ell\le |B_i\cap\mathcal J_\ell|
 =\sum_{r=1}^{\ell}d_r^g\le U_\ell,
 \qquad 1\le\ell\le H.
\]
Hence $\sigma\in\mathcal S^*$ by
Theorem~\ref{thm:characterization}. By \eqref{eq:slot-sums}, the fractional cost of the small jobs on
$M_i$ is at most $R_g$. By \eqref{eq:eptas-small-cost}, rounding
their assignment increases this cost by at most $H\delta T$. Since
the original costs do not exceed their rounded values,
\eqref{eq:budget} gives
\[
\begin{aligned}
 Z_i(\sigma)
 &\le b_g\bar a_i+\bar c(B_i)\\
 &=(1+2\delta)T-R_g+\bar c(B_i\cap\mathcal J_{\mathrm S})\\
 &\le (1+2\delta)T-R_g
      +\sum_{j\in\mathcal J_{\mathrm S}}\bar c_jx_{ij}
      +H\delta T\\
 &\le (1+2\delta)T+H\delta T\\
 &=(1+(H+2)\delta)T.
\end{aligned}
\]
Taking the maximum over all machines gives
$Z(\sigma)\le(1+(H+2)\delta)T$, which proves \textup{(P2)}
with $\theta=H+2$. By Lemma~\ref{lem:threshold-search},
Algorithm~\ref{alg:search} returns a schedule
$\hat\sigma\in\mathcal S^*$ satisfying
$Z(\hat\sigma)\le(1+\epsilon)Z^*$.

Finally, we consider the time complexity of the approximation
scheme. Sorting the jobs and machines and computing $L$ and
$U$ take $O(n\log(n+1)+m\log(m+1))$ time. For a given
$T\ge L$, it takes $O(m+n+HK)$ time to round the costs
and form the sets $\mathcal M_t$,
$\mathcal E_\ell\cap\mathcal W_s$, and
$\mathcal E_\ell^{\mathrm S}$. By
Section~\ref{subsec:eptas-milp}, there are at most
$2^H(HQ)^{O(Q)}$ candidate configurations, each of which
can be generated and checked in $O(HK)$ time. Let
$G_H=|\mathcal G_H|$. The MILP
\eqref{eq:milp-levels}--\eqref{eq:milp-small-weight}
has $G_H$ integer variables, at most $nG_H$ continuous
variables, and $O(Q+HK+n+HG_H)$ constraints, excluding
the nonnegativity constraints. In units of $\lambda$, the coefficient of $z_{gj}$ in
\eqref{eq:milp-small-weight} is $\widetilde c_j\le qQ$ by
\eqref{eq:round-small}, and \eqref{eq:budget} gives
\[
 0\le\frac{R_g}{\lambda}
 =q(Q^2+2Q)-Qb_gt_g-q\sum_{s=1}^K s\alpha_s^g
 \le q(Q^2+2Q).
\]
Since the MILP has only $G_H$ integer variables, it follows from
\citet{Lenstra1983} and \citet{Kannan1987} that we can
solve it in $2^{O(G_H\log(G_H+1))}(nQ)^{O(1)}$ time.

Given a feasible solution, we can form the machine groups and assign the large jobs in $O(G_H+mHK+n)$ time. Assigning the small jobs takes $O(mn^2)$ time by
Lemma~\ref{lem:class-preserving-rounding}. As in
Section~\ref{subsec:general-analysis}, we can implement the SPT rule on all machines in $O(n)$ time by scanning the jobs in the order $n,n-1,\ldots,1$. Since $G_H\le 2^H(HQ)^{O(Q)}$, each call to $\mathbf B_H$ takes
$h(H,Q)(m+n)^{O(1)}$ time for some computable function $h$. By Lemma~\ref{lem:threshold-search}, Algorithm~\ref{alg:search} makes $O(\log(qQ))$ such calls. With $q\le n$ and $Q=\lceil 2(H+3)/\epsilon\rceil$, the overall running time is bounded by $f(H,1/\epsilon)$ times a fixed polynomial in the input size for some computable function $f$.
\end{proof}

The following proposition complements
Theorem~\ref{thm:eptas} by showing that, for every fixed
$H\ge1$, the problem admits no FPTAS unless
$\mathrm{P}=\mathrm{NP}$.

\begin{proposition}
\label{prop:no-fptas}
For every fixed integer $H\ge1$,
$\operatorname{LEX}(\sum C_j,\operatorname{MMC})$ remains
strongly NP-hard even when there are exactly $H$ distinct
processing times and $a_1=\cdots=a_m=0$. Under the same
restrictions, the problem admits no FPTAS unless
$\mathrm{P}=\mathrm{NP}$.
\end{proposition}

\begin{proof}
Following \citet{LeeEtAl2014}, we give a reduction from
\textsc{3-Partition}. Let $c_1,\ldots,c_{3m}$ and $B$ be
positive integers such that $B/4<c_j<B/2$ for each $j$
and $\sum_{j=1}^{3m}c_j=mB$. Consider $m$ machines with
$a_1=\cdots=a_m=0$ and $3m$ jobs with processing time $H$
and respective costs $c_1,\ldots,c_{3m}$. For each
$r=1,\ldots,H-1$, introduce $m$ additional jobs with
processing time $r$ and zero cost. Since
$N_\ell=(\ell+2)m$ for $\ell=1,\ldots,H$,
Theorem~\ref{thm:characterization} implies that a schedule
in $\mathcal S$ belongs to $\mathcal S^*$ if and only if
each machine receives exactly three jobs of processing
time $H$ and one job of each processing time
$r=1,\ldots,H-1$. Since the average machine cost is $B$,
we have $Z^*=B$ if and only if the $3m$ integers can be
partitioned into $m$ triples, each summing to $B$.
Otherwise, $Z^*\ge B+1$ by integrality. This establishes
strong NP-hardness, since \textsc{3-Partition} remains
NP-complete when $B$ is bounded by a polynomial in $m$
\citep{GareyJohnson1979}.

An FPTAS with $\epsilon=1/(2B)$ would distinguish the two
cases in polynomial time, since $(1+\epsilon)B=B+1/2<B+1$
and $1/\epsilon=2B$ is polynomially bounded in $m$.
This would imply $\mathrm{P}=\mathrm{NP}$.
\end{proof}

\section{Concluding remarks}
\label{sec:conclusion}

Based on a characterization of schedules with minimum total
completion time, we have developed a PTAS for
$\operatorname{LEX}(\sum C_j,\operatorname{MMC})$ with additive
assignment costs and arbitrary processing times. When the
number of distinct processing times is fixed, we have
obtained an EPTAS and shown that the problem admits no
FPTAS unless $\mathrm{P}=\mathrm{NP}$. It remains open
whether the problem admits an EPTAS for arbitrary
processing times.

\section*{Declarations}

\paragraph{Competing interests.}
The author declares that there are no known competing financial interests or personal relationships that could have appeared to influence the work reported in this paper.

\paragraph{Data availability.}
No data sets were generated or analyzed in this study.

\paragraph{Use of AI-assisted technologies.}
The author used ChatGPT to assist with language editing. The author takes full responsibility for the content of the article.


\begin{thebibliography}{32}
\bibitem[Bruno et~al.(1974)Bruno, Coffman, and Sethi]{BrunoCoffmanSethi1974}
J.~Bruno, E.~G. Coffman, Jr., and R.~Sethi.
\newblock Scheduling independent tasks to reduce mean finishing time.
\newblock \emph{Communications of the ACM}, 17 (7): 382--387,
  1974.
\newblock \doi{10.1145/361011.361064}.

\bibitem[Carraresi and Gallo(1984)]{CarraresiGallo1984}
P.~Carraresi and G.~Gallo.
\newblock A multi-level bottleneck assignment approach to the bus drivers'
  rostering problem.
\newblock \emph{European Journal of Operational Research}, 16
  (2): 163--173, 1984.
\newblock \doi{10.1016/0377-2217(84)90071-7}.

\bibitem[Coffman and Sethi(1976)]{CoffmanSethi1976}
E.~G. Coffman, Jr. and R.~Sethi.
\newblock Algorithms minimizing mean flow time: Schedule-length properties.
\newblock \emph{Acta Informatica}, 6 (1): 1--14, 1976.
\newblock \doi{10.1007/BF00263740}.

\bibitem[Coffman and Yannakakis(1984)]{CoffmanYannakakis1984}
E.~G. Coffman, Jr. and M.~Yannakakis.
\newblock Permuting elements within columns of a matrix in order to minimize
  maximum row sum.
\newblock \emph{Mathematics of Operations Research}, 9 (3):
  384--390, 1984.
\newblock \doi{10.1287/moor.9.3.384}.

\bibitem[Conway et~al.(1967)Conway, Maxwell, and
  Miller]{ConwayMaxwellMiller1967}
R.~W. Conway, W.~L. Maxwell, and L.~W. Miller.
\newblock \emph{Theory of Scheduling}.
\newblock Addison-Wesley, Reading, MA, 1967.

\bibitem[Das and Wiese(2017)]{DasWiese2017}
S.~Das and A.~Wiese.
\newblock On minimizing the makespan when some jobs cannot be assigned on the
  same machine.
\newblock In K.~Pruhs and C.~Sohler, editors, \emph{25th Annual European
  Symposium on Algorithms (ESA 2017)}, volume~87 of \emph{Leibniz International
  Proceedings in Informatics (LIPIcs)}, pages 31:1--31:14, Dagstuhl, 2017.
  Schloss Dagstuhl--Leibniz-Zentrum f{\"u}r Informatik.
\newblock \doi{10.4230/LIPIcs.ESA.2017.31}.

\bibitem[Dokka et~al.(2012)Dokka, Kouvela, and
  Spieksma]{DokkaKouvelaSpieksma2012}
T.~Dokka, A.~Kouvela, and F.~C.~R. Spieksma.
\newblock Approximating the multi-level bottleneck assignment problem.
\newblock \emph{Operations Research Letters}, 40 (4):
  282--286, 2012.
\newblock \doi{10.1016/j.orl.2012.04.003}.

\bibitem[Eck and Pinedo(1993)]{EckPinedo1993}
B.~T. Eck and M.~Pinedo.
\newblock On the minimization of the makespan subject to flowtime optimality.
\newblock \emph{Operations Research}, 41 (4): 797--801, 1993.
\newblock \doi{10.1287/opre.41.4.797}.

\bibitem[Garey and Johnson(1979)]{GareyJohnson1979}
M.~R. Garey and D.~S. Johnson.
\newblock \emph{Computers and Intractability: A Guide to the Theory of
NP-Completeness}.
\newblock W.~H. Freeman, San Francisco, 1979.

\bibitem[Grage et~al.(2019)Grage, Jansen, and Klein]{GrageJansenKlein2019}
K.~Grage, K.~Jansen, and K.-M. Klein.
\newblock An {EPTAS} for machine scheduling with bag-constraints.
\newblock In \emph{Proceedings of the 31st ACM Symposium on Parallelism in
  Algorithms and Architectures (SPAA 2019)}, pages 135--144, New York, 2019.
  ACM.
\newblock \doi{10.1145/3323165.3323192}.

\bibitem[Gupta and Ho(2001)]{GuptaHo2001}
J.~N.~D. Gupta and J.~C. Ho.
\newblock Minimizing makespan subject to minimum flowtime on two identical
  parallel machines.
\newblock \emph{Computers \& Operations Research}, 28 (7):
  705--717, 2001.

\bibitem[Gupta and Ruiz-Torres(2000)]{GuptaRuizTorres2000}
J.~N.~D. Gupta and A.~J. Ruiz-Torres.
\newblock Minimizing makespan subject to minimum total flow-time on identical
  parallel machines.
\newblock \emph{European Journal of Operational Research}, 125
  (2): 370--380, 2000.
\newblock \doi{10.1016/S0377-2217(99)00386-0}.

\bibitem[Hochbaum and Shmoys(1987)]{HochbaumShmoys1987}
D.~S. Hochbaum and D.~B. Shmoys.
\newblock Using dual approximation algorithms for scheduling problems:
  Theoretical and practical results.
\newblock \emph{Journal of the ACM}, 34 (1): 144--162, 1987.
\newblock \doi{10.1145/7531.7535}.

\bibitem[Hsu(1984)]{Hsu1984}
W.-L. Hsu.
\newblock Approximation algorithms for the assembly line crew scheduling
  problem.
\newblock \emph{Mathematics of Operations Research}, 9 (3):
  376--383, 1984.
\newblock \doi{10.1287/moor.9.3.376}.

\bibitem[Jansen et~al.(2020)Jansen, Klein, and
  Verschae]{JansenKleinVerschae2020}
K.~Jansen, K.-M. Klein, and J.~Verschae.
\newblock Closing the gap for makespan scheduling via sparsification
  techniques.
\newblock \emph{Mathematics of Operations Research}, 45 (4):
  1371--1392, 2020.
\newblock \doi{10.1287/moor.2019.1036}.

\bibitem[Jiang et~al.(2023)Jiang, Tang, Li, Cheng, and
  Ji]{JiangEtAl2023}
Y.~Jiang, X.~Tang, K.~Li, T.~C.~E. Cheng, and M.~Ji.
\newblock Approximation algorithms for bi-objective parallel-machine scheduling
  in green manufacturing.
\newblock \emph{Computers \& Industrial Engineering}, 176: 108949,
  2023.
\newblock \doi{10.1016/j.cie.2022.108949}.

\bibitem[Kannan(1987)]{Kannan1987}
R.~Kannan.
\newblock Minkowski's convex body theorem and integer programming.
\newblock \emph{Mathematics of Operations Research}, 12 (3):
  415--440, 1987.
\newblock \doi{10.1287/moor.12.3.415}.

\bibitem[K{\H{o}}nig(1916)]{Konig1916}
D.~K{\H{o}}nig.
\newblock {\"U}ber {G}raphen und ihre {A}nwendung auf {D}eterminantentheorie
  und {M}engenlehre.
\newblock \emph{Mathematische Annalen}, 77 (4): 453--465,
  1916.
\newblock \doi{10.1007/BF01456961}.

\bibitem[Kononov et~al.(2019)Kononov, Kovalyov, and
  Lin]{KononovKovalyovLin2019}
A.~V. Kononov, M.~Y. Kovalyov, and B.~M.~T. Lin.
\newblock Minimizing machine assignment costs over {$\Delta$}-approximate
  solutions of the scheduling problem {$P\|C_{\max}$}.
\newblock \emph{Theoretical Computer Science}, 793: 70--78, 2019.
\newblock \doi{10.1016/j.tcs.2019.05.024}.

\bibitem[Lee et~al.(2014)Lee, Leung, Jia, Li, Pinedo, and Lin]{LeeEtAl2014}
K.~Lee, J.~Y.-T. Leung, Z.-h. Jia, W.~Li, M.~L. Pinedo, and B.~M.~T. Lin.
\newblock Fast approximation algorithms for bi-criteria scheduling with machine
  assignment costs.
\newblock \emph{European Journal of Operational Research}, 238
  (1): 54--64, 2014.
\newblock \doi{10.1016/j.ejor.2014.03.026}.

\bibitem[Lenstra(1983)]{Lenstra1983}
H.~W. Lenstra, Jr.
\newblock Integer programming with a fixed number of variables.
\newblock \emph{Mathematics of Operations Research}, 8 (4):
  538--548, 1983.
\newblock \doi{10.1287/moor.8.4.538}.

\bibitem[Leung and Young(1989)]{LeungYoung1989}
J.~Y.-T. Leung and G.~H. Young.
\newblock Minimizing schedule length subject to minimum flow time.
\newblock \emph{SIAM Journal on Computing}, 18 (2): 314--326,
  1989.
\newblock \doi{10.1137/0218022}.

\bibitem[Leung et~al.(2012)Leung, Lee, and Pinedo]{LeungLeePinedo2012}
J.~Y.-T. Leung, K.~Lee, and M.~L. Pinedo.
\newblock Bi-criteria scheduling with machine assignment costs.
\newblock \emph{International Journal of Production Economics}, 139
  (1): 321--329, 2012.
\newblock \doi{10.1016/j.ijpe.2012.05.016}.

\bibitem[Li et~al.(2016)Li, Zhang, Leung, and Yang]{LiZhangLeungYang2016}
K.~Li, X.~Zhang, J.~Y.-T. Leung, and S.-L. Yang.
\newblock Parallel machine scheduling problems in green manufacturing industry.
\newblock \emph{Journal of Manufacturing Systems}, 38: 98--106, 2016.
\newblock \doi{10.1016/j.jmsy.2015.11.006}.

\bibitem[Li and Ou(2024)]{LiOu2024}
W.~Li and J.~Ou.
\newblock Approximation algorithms for scheduling parallel machines with an
  energy constraint in green manufacturing.
\newblock \emph{European Journal of Operational Research}, 314
  (3): 882--893, 2024.
\newblock \doi{10.1016/j.ejor.2023.11.008}.

\bibitem[Li and Ou(2025)]{LiOu2025}
W.~Li and J.~Ou.
\newblock The generalized assignment problem with fixed processing times and
  uniform processing costs to minimize total cost.
\newblock \emph{European Journal of Operational Research}, 327
  (2): 420--431, 2025.
\newblock \doi{10.1016/j.ejor.2025.05.031}.

\bibitem[Lin and Liao(2004)]{LinLiao2004}
C.-H. Lin and C.-J. Liao.
\newblock Makespan minimization subject to flowtime optimality on identical
  parallel machines.
\newblock \emph{Computers \& Operations Research}, 31 (10):
  1655--1666, 2004.
\newblock \doi{10.1016/S0305-0548(03)00113-8}.

\bibitem[Ravi and Tun{\c{c}}el(2020)]{RaviTuncel2020}
P.~S. Ravi and L.~Tun{\c{c}}el.
\newblock Approximation ratio of {LD} algorithm for multi-processor scheduling
  and the {C}offman--{S}ethi conjecture.
\newblock \emph{Information Processing Letters}, 159--160: 105959,
  2020.
\newblock \doi{10.1016/j.ipl.2020.105959}.

\bibitem[Ravi et~al.(2016)Ravi, Tun{\c{c}}el, and Huang]{RaviTuncelHuang2016}
P.~S. Ravi, L.~Tun{\c{c}}el, and M.~Huang.
\newblock Worst-case performance analysis of some approximation algorithms for
  minimizing makespan and flowtime.
\newblock \emph{Journal of Scheduling}, 19 (5): 547--561,
  2016.
\newblock \doi{10.1007/s10951-015-0467-4}.

\bibitem[Shmoys and Tardos(1993)]{ShmoysTardos1993}
D.~B. Shmoys and {\'E}.~Tardos.
\newblock An approximation algorithm for the generalized assignment problem.
\newblock \emph{Mathematical Programming}, 62 (1--3):
  461--474, 1993.
\newblock \doi{10.1007/BF01585178}.

\bibitem[Jiang et~al.(2023)Jiang, Lee, and Pinedo]{JiangLeePinedo2023}
X.~J. Jiang, K.~Lee, and M.~L. Pinedo.
\newblock Approximation algorithms for bicriteria scheduling problems on
  identical parallel machines for makespan and total completion time.
\newblock \emph{European Journal of Operational Research}, 305
  (2): 594--607, 2023.

\bibitem[Li et~al.(2025)Li, Xie, Zhao, Chen, and Zhou]{LiXieZhaoChenZhou2025}
K.~Li, F.~Xie, X.~Zhao, J.~Chen, and T.~Zhou.
\newblock Parallel machine scheduling with a total energy consumption
  limitation for minimizing total completion time.
\newblock \emph{Engineering Optimization}, 57(7): 1800--1827, 2025.
\newblock \doi{10.1080/0305215X.2024.2372630}.

\bibitem[Page and Solis-Oba(2020)]{PageSolisOba2020}
D.~R. Page and R.~Solis-Oba.
\newblock Makespan minimization on unrelated parallel machines with
  a few bags.
\newblock \emph{Theoretical Computer Science}, 821: 34--44, 2020.
\newblock \doi{10.1016/j.tcs.2020.03.013}.

\bibitem[Chen et~al.(2016)Chen, Jansen, Luo, and
  Zhang]{ChenJansenLuoZhang2016}
L.~Chen, K.~Jansen, W.~Luo, and G.~Zhang.
\newblock An efficient {PTAS} for parallel machine scheduling
  with capacity constraints.
\newblock In \emph{Combinatorial Optimization and Applications
  (COCOA 2016)}, volume 10043 of \emph{Lecture Notes in
  Computer Science}, pages 608--623, Cham, 2016. Springer.
\newblock \doi{10.1007/978-3-319-48749-6_44}.

\bibitem[Li et~al.(2025)Li, Chen, Kovalyov, and Ou]
{LiChenKovalyovOu2025}
W.~Li, X.~Chen, M.~Y.~Kovalyov, and J.~Ou.
\newblock Uniform and identical parallel machine scheduling
  with costs under a budget constraint.
\newblock Manuscript, 2025.
\end{thebibliography}
\end{document}